%% file: main.tex
\documentclass[11pt]{article}
\usepackage{amssymb, amsmath, amsthm}
\usepackage{mathtools}
\usepackage[colorlinks=true, linkcolor=blue, citecolor=blue, urlcolor=blue]{hyperref}

\usepackage{xcolor}

\usepackage{verbatim}

\usepackage{enumitem}

\usepackage{flexart}
\newcommand{\MuseSpark}{Muse Spark }
\newcommand{\HumanLabel}{
({\bfseries\sffamily\color{humancolor!70}Human})
}
\newcommand{\AILabel}{
({\bfseries\sffamily\color{aicolor!70}AI})
}
\flexset{
titlefont = \large
\bfseries
\spaceskip1.3
\fontdimen2\font
plus1.3
\fontdimen3,
aboveprimary = 0.5em,
authorwidth = 0.8\textwidth,
}
\input{stylelibrary}
\newcommand{\Muse}{\footnotesize with {Muse Spark} via {\ttfamily \href{http://meta.ai}{meta.ai}}}

\title{String two-point function $=$ height function on a curve}

\newfanote{orig}{Originating author}

\primaryauthors{
{\scshape Anindya Dey},
{\scshape Gabriel Herczeg}, 
{\scshape An Huang}\!
\fanote{orig},
\\
{\scshape Nicolas Jaramillo Torres},
and
{\scshape Jacob H. Swenberg}
\\
\Muse
}

\flexabstract{%
We generalize the recently demonstrated equivalence between local heights and boundary propagators on the Tate curve to any curve over a $p$-adic local field with semistable reduction. 
Specifically, we show that the boundary two-point function of a $p$-adic string theory with the curve as the asymptotic boundary coincides with the N\'eron local height pairing on degree zero divisors. We remark on the use of AI in this research, see Statement of AI use.
}

\newtheorem{thm}{Theorem}[section]

\newtheorem{lem}[thm]{Lemma}
\newtheorem{prop}[thm]{Proposition}

\theoremstyle{definition}
\newtheorem{defn}[thm]{Definition}

\newtheorem{rem}[thm]{Remark}

\numberwithin{equation}{section}

\DeclareMathOperator{\Hom}{Hom}

\DeclareMathOperator{\Div}{Div}
\newcommand{\Z}{\mathbb Z}
\newcommand{\Q}{\mathbb Q}
\newcommand{\F}{\mathbb F}
\newcommand{\K}{\mathbb K}
\newcommand{\cO}{\mathcal O}
\newcommand{\cX}{\mathcal X}

\newcommand{\ol}{\overline}

\newcommand{\R}{\mathbb{R}}

\newcommand{\N}{\mathbb{N}}

\newcommand{\frakm}{\mathfrak{m}}
\newcommand{\sm}{\mathrm{sm}}

\DeclareMathOperator{\spec}{Spec}

\DeclareMathOperator{\Ima}{Im}
\DeclareMathOperator{\supp}{supp}
\DeclareMathOperator{\ch}{ch}
\def\div{\operatorname{div}}

\begin{document}

\maketitle

\renewcommand{\thefootnote}{\arabic{footnote}}
\setcounter{footnote}{0}

\section{Introduction}

\begin{humanblock}
 A link between arithmetic geometry and physics was revealed in \cite{HJ2026} by identifying the N\'eron local height on the Tate curve with the boundary two-point function of a certain $p$-adic string theory where the Tate curve arises as the asymptotic boundary. A connection between string theory and arithmetic geometry in this general direction was anticipated by Yuri Manin in the late 1980s \cite{M1989}. An immediate question is whether this identification extends to arbitrary algebraic curves. The main purpose of this paper is to answer this question affirmatively at places of semistable reduction: we show that for any curve $X$ with semistable reduction over a $p$-adic local field, the boundary two-point function of the $p$-adic string theory agrees with the N\'eron local height function (up to a sign convention). Thus, string theory and arithmetic geometry are closely linked on a fundamental level. 

The study of $p$-adic strings originated in the late 1980s, when it was discovered that the genus zero 4-tachyon scattering amplitude satisfies a striking adelic product formula \cite{BFOW1988, Z1989}. However, soon afterwards, research directions mostly turned to a series of groundbreaking discoveries involving very fruitful interactions between quantum field theory and string theory on one hand, and differential geometry and topology on the other hand. Compared to subjects like differential geometry, topology, and the theory of differential equations, arithmetic geometry has so far mostly stayed on the sidelines of theoretical physics. In the last decade, there has been a revival of $p$-adic physics, as simplified or toy models, or computational tools, to help understand Archimedean physics. This paper continues that trend in another direction, by further examining the aforementioned link between string theory and arithmetic geometry. We hope this bridge can serve as a starting point for more substantial interactions between these two fields.

In \cite{HJ2026}, 
the two-point function was computed from 
the boundary dual action of \cite{HJ2025}. 
Equivalently, one can compute a properly 
normalized asymptotic boundary limit of a 
Neumann function in the bulk as in 
\cite{CMZ1989}, 
which is more convenient to work with for a general curve. 
The approach taken here is to identify the boundary limit of the Neumann function with 
the N\'eron local height function. 
Roughly speaking, the idea of the identification goes as follows:
the N\'eron local height can be decomposed as the sum of a naive intersection pairing and a ``vertical correction''. The latter can be expressed in terms of a Green's function on the dual graph of the special fiber of a semistable model of the curve, which in turn follows from the identification of the intersection form on the special fiber and the graph Laplacian on the dual graph. The Green's function on this dual graph is related to the Neumann function on a suitably defined ``bulk'' graph via electrical network theory.

The rest of the paper is organized as follows. In Section \ref{sec:preliminaries}, we review some preliminaries on the local height pairing. In Section \ref{main}, we state and prove the main theorem \ref{M}. In Section \ref{sec:good}, we consider the case of good reduction in detail. In Section \ref{sec:discussion}, we reflect on the utility of \MuseSpark in the current work, and we discuss possible directions for further investigation. 
\end{humanblock}
    
\section*{Statement of AI Use}

\begin{humanblock}
This paper was developed through collaboration between researchers and Muse Spark (AI model) via the \href{http://meta.ai}{meta.ai} chat interface. The model helped explore ideas, develop candidate arguments, and draft material. Researchers guided the work, checked and corrected the mathematics, and take ownership for the final manuscript. Following \cite{schmitt2025extremal}, margin markers identify human-drafted \!\!\HumanLabel and AI-assisted material \!\!\AILabel separately.
\end{humanblock} 

\section*{Concurrent Work}
\begin{humanblock}
We are not aware of any concurrent work on this topic.
\end{humanblock}

\section{Preliminaries on local height}\label{sec:preliminaries}

\begin{aiblock}
In this section, we fix conventions for the N\'eron--Tate local height pairing and for regular semistable models.

For an abelian group $A$, we denote by $A_\R$ the $\R$-vector space $A\otimes_\Z \R$. 
In particular, we restrict to curves with semistable reduction.
Hence, the special fiber of a regular integral model is reduced, and no multiplicities of irreducible components occur.

\subsection{Non-Archimedean setup and semistable models}

Let $K$ be a non-Archimedean local field. Let $\cO$ be its valuation 
ring, let $\frakm=(\pi)$ be the maximal ideal with uniformizer $\pi$, 
let $\F=\cO/\mathfrak{m}$ be the residue field of characteristic $p$, 
and let $q=|\F|$ (a power of $p$).
We fix the normalized valuation $v_{K}:K^{\times}\to\Z$ with $v_{K}
(\pi)=1$ and the normalized absolute value $|\pi|_{K}=q^{-1}$. 
We write $\log$ for the natural logarithm; all formulas are homogeneous 
in the choice of $\log q$, and we set $\log |\pi|_{K}^{-1}=\log q$.

For the remainder of Section \ref{sec:preliminaries}, let $X$ be a smooth, projective, geometrically connected curve over $K$ of genus $g\ge 1$.\footnote{For $g = 0$, the integral model defined below might not be unique. However, our results should still hold in this case.}
\end{aiblock}
\begin{humanblock}
\begin{defn}\label{defn:divisors}
Let $Y$ be a scheme. By a \emph{divisor on $Y$\!,} we mean a Cartier divisor on $Y$. We denote the group of Cartier divisors on $Y$ by $\Div(Y)$, and its degree zero subgroup by $\Div^0(Y)$.

For $X$ as above, we write $\Z[X(K)]$ for the free abelian group on the set $X(K)$ of $K$-points on $X$. We write
\begin{equation}     
     \Z[X(K)]^0 = \Z[X(K)] \cap \Div^0(X) \subset \Div(X).
\end{equation}     
\end{defn}
\begin{rem}\label{rem:divisor-convention}
Recall that a divisor on $X$ could include closed points of $X$ whose residue field is strictly larger than $K$. Therefore, $\Z[X(K)]$ is a strict subgroup of $\Div(X)$.
\end{rem}
\end{humanblock}
\begin{aiblock}
We assume that $X$ has semistable reduction, and that $X(K) \neq \emptyset$. We further assume that there exists a regular model
\begin{equation}
\cX \longrightarrow \spec \cO
\end{equation}
which is proper, flat, with generic fiber $\cX_{K} = \cX\times_{\spec \cO}\spec K=X$ and such that $\cX$ is regular and the special fiber $\cX_{\F}$ is a reduced divisor with strict normal crossings. Moreover $\cX_{\F}$ is a nodal curve. That is,
\begin{equation}
\cX_{\F}= \sum_{i\in I} C_{i}
\end{equation}
is a sum of smooth irreducible components $C_{i}$ meeting transversally in ordinary double points, with no component having multiplicity greater than one. This is the semistable case, and it is the only case used in the sequel. We denote by $\cX_{\F}^{\mathrm{sm}}$ the smooth locus of $\cX_{\F}$.

\begin{rem}\label{rem:minimal-semistable-model}
Let $C/K$ be a smooth projective geometrically connected curve of genus $g\ge 1$, and assume $C$ has semistable reduction, i.e. admits at least one proper flat model $\mathcal{C}/\mathcal{O}$ with $C$ as generic fiber and reduced special fiber an $\F$-curve with only ordinary double points as special fiber.
Then the minimal regular model $\mathcal{C}^{\min}/\mathcal{O}$ of $C$ exists and is semistable, and it dominates any other regular semistable model; in particular it is unique up to unique $\mathcal{O}$-isomorphism inducing the identity on $C$.
The minimal desingularization of any semistable model coincides with $\mathcal{C}^{\min}$.
Contracting in $\mathcal{C}^{\min}$ all $(-1)$- and $(-2)$-curves in the special fiber yields the stable model $\mathcal{C}^{\rm st}/\mathcal{O}$, which is semistable and has no rational $(-1)$ or $(-2)$ components.
If $g\ge 2$, $\mathcal{C}^{\rm st}$ is stable in the sense of Deligne-Mumford and is unique up to unique $\mathcal{O}$-isomorphism restricting to ${\rm id}_C$ on the generic fiber; if $\mathcal{C}_1,\mathcal{C}_2$ are two stable models of $C$, the birational map $\mathcal{C}_1\dashrightarrow\mathcal{C}_2$ extending ${\rm id}_C$ is an isomorphism.
In particular existence of one semistable model implies existence and uniqueness of the stable model. A non-minimal semistable model is not unique, being obtained from $\mathcal{C}^{\min}$ by blowing up closed points in the smooth locus of the special fiber. See \cite[Cor.~1.3]{deligne1969irreducibility}, \cite[Ch.~9-10]{BLR}, \cite[Prop.~10.3.22, Thm.~10.3.34]{Liu2002}.
\end{rem}    

By standard theory of arithmetic surfaces, the special fiber $\cX_\F$ of $\cX$ is connected. Let $I$ be the finite index set of irreducible components. The dual (multi-)graph $\Gamma=\Gamma(\cX_{\F})$ is defined as follows. Vertices $v_{i}$ correspond to components $C_{i}$, $i\in I$. For each node $x\in \cX_{\F}$ lying on $C_{i}\cap C_{j}$ with $i\neq j$, we have an edge $e$ joining $v_{i}$ and $v_{j}$. Thus, the number of edges between $v_i$ and $v_j$ is equal to $C_i\cdot C_j$.
Then $\Gamma$ is a connected finite graph, since $X$ is geometrically connected.
We equip each edge with length $1$. The associated metric graph is also denoted by $\Gamma$. Its genus is the first Betti number $b_{1}(\Gamma)$.

\end{aiblock}
\begin{humanblock}
For the remainder of this section, we fix a measure on $\Gamma$ with total volume $1$: that is, a function
    \begin{equation} 
    \mu : V(\Gamma) \to \R\quad\text{such that}\quad \sum_{v \in V(\Gamma)} \mu (v) = 1. 
    \end{equation}
We write $\Div(\Gamma)$ for the free abelian group on $V(\Gamma)$, which we view as a direct summand of the group $\Div(\cX)$ of Weil divisors on $\cX$ (equivalently, Cartier divisors, since $\cX$ is regular). 

The image of $\Div(\Gamma)$ in $\Div(\cX)$ is the subgroup of \emph{vertical divisors} on $\cX$ (i.e. divisors with support in the special fiber $\cX_\F$).
We will frequently identify $\Div(\Gamma)_{\R}$ with $\R^{|I|}$ via an arbitrary fixed ordering on $I$.

We define
    \begin{equation} 
    \Div^0(\Gamma) = \left\{\sum_{x \in V(\Gamma)} n_x x : \sum_{x \in V(\Gamma)} n_x = 0\right\}. 
    \end{equation}
    \begin{equation} 
    \Div^0_\mu(\Gamma) = \left\{\sum_{x \in V(\Gamma)} n_x x : \sum_{x \in V(\Gamma)} n_x \mu(x) = 0\right\}. 
    \end{equation}
Note that for a general $\mu$, we have $\Div^0(\Gamma) \neq \Div^0_\mu(\Gamma)$.
However, when $\mu_u$ is the uniform measure $\mu_u(v)=|V(\Gamma)|^{-1}, \quad \forall v \in V(\Gamma)$, we have $\Div_{\mu_u}^0(\Gamma) = \Div^0(\Gamma)$.

\end{humanblock}
\begin{aiblock}
For a $K$-rational point $P\in X(K)$, the closure of $P$ in $\cX$ is a section
\begin{equation}
\overline{P}\in \Div(\cX)
\end{equation}
finite flat over $\cO$, intersecting $\cX_{\F}$ transversally in a single point of $\cX_{\F}^{\mathrm{sm}}$. Indeed, regularity of $\cX$ and the fact that $\cX_{\F}$ is reduced imply that any section meets the special fiber in the smooth locus (for example, if $\ol{P}$ meets the special fiber at a node with local equation $xy=\pi$, then the section would not be Cartier). In particular $\overline{P}$ does not contain any component $C_{i}$ and meets exactly one component, denoted $r(P)$, with intersection multiplicity one (c.f. {\cite[Prop 9.1.32]{Liu2002}}). 
We refer to the map ${r:X(K)\to V(\Gamma)}$ as the \emph{reduction map}. For $D=\sum n_{P}P \in \Z[X(K)]$ we put 
\begin{equation}
    \overline{D}=\sum n_{P}\overline{P} \text{ and } r(D)=\sum n_{P}r(P)\in \Div(\Gamma)
\end{equation}
which gives an extension of the reduction map to a $\Z$-linear map $r : \Z[X(K)] \to \Div(\Gamma)$ which preserves degrees. 

\subsection{Intersection theory}

We use the intersection pairing on $\cX$. For distinct irreducible divisors $D_{1},D_{2}$ on $\cX$ without common component, and for a closed point $x\in\cX_{\F}$,
\begin{equation}
(D_{1}\cdot D_{2})_{x}= \operatorname{length}_{\cO_{\cX,x}} \cO_{\cX,x}/(f_{1},f_{2})
\end{equation}
where $f_{i}$ is a local equation of $D_{i}$ at $x$, and
\begin{equation}
(D_{1}\cdot D_{2})=\sum_{x\in\cX_\F} (D_{1}\cdot D_{2})_{x}.
\end{equation}
This extends bilinearly to divisors with no common component. In particular for a horizontal divisor of the form $\overline{P}$ with $P \in \cX(K) = X(K)$ and a vertical component $C_{i}$, 
\begin{equation}
(\overline{P}\cdot C_{i})=
\begin{cases}
1 & \text{if } r(P)=C_i,\\
0 & \text{otherwise,}
\end{cases}
\end{equation}
and for $i\neq j$, $(C_{i}\cdot C_{j})$ equals the number of nodes where $C_{i}$ meets $C_{j}$. Since $\cX_{\F}=\sum_{i}C_{i}$ is a fiber of the flat morphism $\cX\to\spec\cO$, we have $(\cX_{\F}\cdot C_{j})=0$ for every $j$. Because $\cX_{\F}$ is reduced, this gives
\begin{equation}
(C_{j}\cdot C_{j})= -\sum_{i\neq j} (C_{i}\cdot C_{j})
\end{equation}
for every $j$. Thus the intersection matrix $M=\bigl((C_{i}\cdot C_{j})\bigr)_{i,j\in I}$ has row sums zero, is symmetric, negative semidefinite, and its kernel is generated by the vector $(1,\dots,1)$, corresponding to the whole fiber $\cX_{\F}$. Its rank is $|I|-1$. The matrix $M$ coincides with the (negative-semidefinite) Laplacian matrix of the dual graph $\Gamma$, counted with edge multiplicities.

\begin{lem}
\label{lem:intersection}
Assume $\cX$ is a regular semistable model as above. Then $M$ satisfies the properties stated above.
\end{lem}
\begin{proof}
Connectedness of $\cX_{\F}$ is standard for a proper flat model with geometrically connected generic fiber. 
The formula $(\cX_{\F}\cdot C_{j})=0$ follows from the fact that $\cX_{\F}=\div(\pi)$ is principal. 
Since $\cX_{\F}=\sum_{i}C_{i}$ with all coefficients equal to one by semistability, expansion gives $\sum_{i}(C_{i}\cdot C_{j})=0$, whence the self-intersection formula. 
Symmetry is clear. That $M$ is the negative semidefinite Laplacian of $\Gamma$ follows from the definition of 
$\Gamma$: off-diagonal entries count edges, diagonal entries are minus the valence. 
The kernel statement follows from connectedness of $\Gamma$ (see the discussion surrounding the definition of $\Gamma$ above) and the standard fact that the Laplacian of a connected graph has one-dimensional kernel spanned by constant functions. 
The negative semidefinite property follows from {\cite[Thm 9.1.23]{Liu2002}}.

\end{proof}

\subsection{The vertical correction}

Let $D\in \Z[X(K)]^0$. Write $\overline{D}$ for its closure. Put $b_{i}= (\overline{D}\cdot{C_{i}})\in\Z$. Then $\sum_{i} b_{i}= \deg D =0$, because $(\overline{D}\cdot\cX_{\F})=\deg D$.

\begin{lem}
\label{lem:Phi}
For every $D\in\Z[X(K)]^0$ there exists a unique vertical $\R$-divisor
\begin{equation}
\Phi(D)=\sum_{i\in I} a_{i}C_{i}\in \Div(\Gamma)_{\R} \subset \Div(\cX)_\R
\end{equation}
such that
\begin{equation}
\Phi(D)\cdot C_j = \ol{D}\cdot C_j \qquad\text{for all } j\in I.
\end{equation}
The divisor $\Phi(D)$ is unique up to addition of a rational multiple of $\cX_{\F}$, and there is a unique choice of $\Phi(D)$ in $\Div^0_\mu(\Gamma)_\R$. In other words, further requiring that $\sum_i a_i\mu(C_i) = 0$ makes $\Phi(D)$ unique.
\end{lem}
\begin{proof}
We must solve $M a = b$, where $a=(a_{i}) \in \R^{|I|}$, $b=(b_{i})\in \R^{|I|}$. Since $M$ is symmetric with kernel generated by $\mathbf{1}=(1,\dots,1)$, its image is the orthogonal complement of $\mathbf{1}$ with respect to the standard dot product. The condition $b\cdot\mathbf{1}= \sum_{i}b_{i}=0$ is exactly $\deg D=0$, hence $b\in\Ima M$. Therefore a solution exists. Two solutions differ by an element of $\ker M$, that is by a multiple of $\mathbf{1}$, which corresponds to adding a multiple of $\cX_{\F}$. Imposing $\sum_{i}a_{i}\mu(C_i)=0$ selects a unique representative (since $\sum_i \mu(C_i) = 1$). Because $M$ has integer entries and $b$ integral, $a$ can be taken to have rational entries.
\end{proof}

We refer to a divisor $\Phi(D)$ satisfying Lemma {\ref{lem:Phi}} as the \emph{vertical correction (with respect to $\mu$)}. It depends linearly on $D$. 

We denote by $L=-M$ the positive semidefinite Laplacian of $\Gamma$. For $D\in\Z[X(K)]^0$, the vector $b$ equals $r(D)$ viewing both in $\Div(\Gamma)_\R$.
    
\end{aiblock}

\begin{humanblock}
\begin{rem}\label{rem:laplacian}
Viewing $L$ as a matrix, we will sometimes denote by $L(u,v)$ the $(u,v)$-entry of $L$ (equal to $-(C_u \cdot C_v)$). Then for a function $f : V(\Gamma) \to \R$ (viewed as a vector in $\R^{|I|}$ via $(f(u))_{u \in I}$), we have
\begin{equation}
     (Lf)(u) = \sum_v L(u,v)f(v).
\end{equation}
We give a slightly more abstract description below.
\end{rem}

\begin{rem}\label{rem:phi-via-laplacian}
We view the intersection pairing on vertical divisors as a negative semidefinite form on $\Div(\Gamma)_\R$, giving a map
\begin{align} 
\begin{split}
M : \Div(\Gamma)_\R &\to \Div(\Gamma)_\R^\vee = \Hom_\R(\Div(\Gamma)_\R,\R) \\
E &\longmapsto (C_i \mapsto E\cdot C_i).
\end{split}
\end{align} 
In light of Lemma \ref{lem:intersection}, 
the kernel of $M$ thus defined is spanned by $\cX_\F = \sum_i C_i$, which is not contained in the subspace $\Div^0_\mu(\Gamma)_\R$. Hence, $M$ restricts to an injection
    \begin{equation} 
    M : \Div^0_\mu(\Gamma)_\R \hookrightarrow \Div(\Gamma)_\R^\vee. 
    \end{equation}
Since the usual degree map 
\begin{equation}
    \Div(\Gamma)_\R \to \R
\end{equation}
given by 
\begin{equation}
    \sum_x n_x x \mapsto \sum_x n_x
\end{equation}
is split by $1 \mapsto \frac{1}{|I|}\cX_\F$, 
composing the above map with the surjection 
$\Div(\Gamma)_\R^\vee \to \Div^0(\Gamma)_\R^\vee$ 
gives an isomorphism
    \begin{equation} 
    M : \Div^0_\mu(\Gamma)_\R \xrightarrow{\sim} \Div^0(\Gamma)_\R^\vee. 
    \end{equation}

On the other hand, given $D \in \Z[X(K)]$, we may view $r(D)$ 
as an element of $\Div(\Gamma)_\R^\vee$ via 
$r(D)(C_i) = \ol D \cdot C_i$, 
or as an element of $\Div^0(\Gamma)^\vee_\R$.

We can rephrase Lemma \ref{lem:Phi} as follows: for all $D \in \Z[X(K)]^0$, there exists a unique 
$\Phi(D) \in \Div^0_\mu(\Gamma)_\R$ such that $M(\Phi(D)) = r(D)$.

Furthermore, the graph Laplacian is usually defined as follows: for 
$f : V(\Gamma) \to \R$, we set
    \begin{equation} 
    (Lf)(v) = \sum_{w\sim v} (f(v) - f(w)). 
    \end{equation}
Here, the sum is taken over all edges incident on $v$ (with multiplicity). In terms of intersections,
    \begin{align} (Lf)(C_i) &= \sum_{j \neq i} (C_i\cdot C_j)(f(C_i) - f(C_j)) \\
    &= -f(C_i)C_i^2 - C_i \cdot \sum_{j\neq i} f(C_j)C_j \\
    &= -C_i\cdot \sum_{j} f(C_j)C_j. 
    \end{align}
If we identify $\Div(\Gamma)_\R \cong \Div(\Gamma)_\R^\vee$ via
    \begin{equation} 
    \left(\sum_i a_i C_i\right)(C_j) = a_j, 
    \end{equation}
and view $M : \Div(\Gamma)_\R^\vee \to \Div(\Gamma)_\R^\vee$ by
    \begin{equation} 
    (M\phi)(D) = \left(\sum_i \phi(C_i)C_i\right)\cdot D, 
    \end{equation}
then the linear extension of $L$ to a map $\Div(\Gamma)_\R^\vee \to \Div(\Gamma)_\R^\vee$ satisfies
\begin{equation}\label{eqn:dual}
(L\phi)(D) = (-M\phi)(D). 
\end{equation}
By Lemma \ref{lem:intersection}, we see that $L\phi = 0$ if and only if $\phi$ is constant on $V(\Gamma)$.

As a consequence of Lemma \ref{lem:Phi} we see that $\Phi(D)$ is uniquely characterized by the following property: if $\phi \in \Div(\Gamma)_\R^\vee$ satisfies
    \begin{equation} 
    L\phi = -r(D),\qquad \sum_i \phi(C_i)\mu(C_i) = 0, 
    \end{equation}
then
    \begin{equation} 
    \Phi(D) = \sum_i \phi(C_i)C_i. 
    \end{equation}
\end{rem}
\end{humanblock}
\begin{aiblock}

\subsection{Non-Archimedean local height}

We now define the local N\'eron pairing in the semistable case.

\begin{defn}
\label{defn:local}
Let $D_{1},D_{2}\in\Z[X(K)]^0$ have disjoint support on $X$. Choose a regular semistable model $\cX$ as above. Let $\overline{D}_{i}$ be the closures and $\Phi(D_{i})$ as in Lemma~\ref{lem:Phi}. Note that
    \begin{equation} 
    \Phi(D_1)\cdot \ol{D_2} = 
    \Phi(D_1)\cdot \Phi(D_2) 
    \end{equation}
as a consequence of Lemma \ref{lem:Phi}.
Define
\begin{align}
h(D_1,D_2) &= -\beta\bigl((\overline{D_1}-\Phi(D_1))\cdot \overline{D}_{2}\bigr) \\
&= -\beta(\ol{D_1}\cdot\ol{D_2}) + \beta(\Phi(D_1)\cdot \Phi(D_2)).
\end{align}
where $\beta = \log(q)/[K:\Q_p]$ and the intersection number is the usual intersection on $\cX$. 

\end{defn}

\end{aiblock}

\begin{humanblock}
\begin{rem}
Definition~\ref{defn:local} should be compared with the construction in \cite[Ch. XIV, \S 3]{CornellSilverman}. Our definition is almost identical to the construction in loc. cit., except we have normalized the height to be preserved under extensions and automorphisms of the ground field $K$.
\end{rem}
\end{humanblock}

\begin{aiblock}
Write
\begin{equation}
\label{local height}
h(D_{1},D_{2})= i_{v}(D_{1},D_{2})+j_{v}(D_{1},D_{2})
\end{equation}
with
\begin{equation}
i_{v}(D_{1},D_{2}) = -\beta(\overline{D}_{1}\cdot\overline{D}_{2}),\qquad
j_{v}(D_{1},D_{2}) = \beta(\Phi(D_{1})\cdot\overline{D}_{2}).
\end{equation}
The term $i_{v}$ is the finite intersection contribution; it vanishes if the reductions of the supports are distinct points of $\cX_{\F}^{\mathrm{sm}}$. The term $j_{v}$ depends only on the reduction graph.

\begin{prop}
\label{prop:properties}
The pairing $h(-,-)$ defined in Definition~\ref{defn:local} is the unique function which satisfies the following properties:
\begin{enumerate}
\item It is symmetric and bi-additive on pairs of degree zero divisors with disjoint support.
\item For $f\in K(X)^{\times}$ with $\div(f)$ supported on $K$-points and $D\in\Z[X(K)]^0$ with support disjoint from $\div(f)$,
\begin{equation}
h(D,\div(f))= \log |f(D)|_{p},
\end{equation}
where $f(D)=\prod_{P} f(P)^{n_{P}}$ if $D=\sum n_{P}P$ and $|\cdot |_p$ is the extension of the usual $p$-adic absolute value to $\ol\Q_p \supset K$, i.e. 
\begin{equation}
    |\cdot|_p^{[K:\Q_p]} = |\cdot|_K.
\end{equation}
\item For fixed $D_{2}$, the function $P\mapsto h(P-P_{0},D_{2})$ is continuous (i.e. locally constant) on $X(K)\setminus\supp D_{2}$ for the $v$-adic topology.
\item The pairing is invariant under finite extension of $K$, and it does not depend on the choice of regular semistable model $\cX$.
\end{enumerate}
The pairing extends to all degree zero divisors (not necessarily with disjoint support, not necessarily in $\Z[X(K)]$).
\end{prop}
\begin{proof}
See {\cite[Ch. XIV]{CornellSilverman}} and the references therein.
\end{proof}

\begin{defn}\label{defn:greens-function}
A \emph{Green's function on $\Gamma$ (with respect to $\mu$)} is a symmetric function
    \begin{equation} 
    g_\mu : V(\Gamma)\times V(\Gamma) \to \R 
    \end{equation}
such that for each $x\in V(\Gamma)$,
\begin{equation}
L_{y} g_\mu(x,y)=\delta_{x}(y)-\mu(y),\qquad\sum_{y}g_\mu(x,y)\mu(y)=0,
\end{equation}
where $L_{y}$ is the Laplacian in the $y$-coordinate.
\end{defn}

\begin{lem}\label{lem:greens-unique}
The Green's function $g_\mu$ of Definition~\ref{defn:greens-function} is unique.
\end{lem}
\begin{proof}
If $g'_\mu$ also satisfies the same conditions, then
    \begin{equation} L_y (g_\mu - g'_\mu) = 0,\qquad \sum_y (g_\mu-g'_\mu)(x,y)\mu(y) = 0. \end{equation}
The first equation says that $g_\mu(x,y)-g_\mu'(x,y)$ depends only on $x$. By symmetry, $g_\mu-g'_\mu$ must be constant. The second equation above forces $g_\mu-g_\mu' = 0$ (since $\sum_y \mu(y) = 1$).
\end{proof}

\begin{prop}
\label{prop:graph}
Extend $g_\mu$ to a bilinear function on $\Div(\Gamma)_\R \times \Div(\Gamma)_\R$.
Then for $D_{1},D_{2}\in\Z[X(K)]^0$ with disjoint support,
\begin{equation}
j_{v}(D_{1},D_{2}) = -\beta g_\mu(r(D_1),r(D_2)) = \beta(\Phi(D_1)\cdot \Phi(D_2)).
\end{equation}

\end{prop}
\begin{proof}
Let $D_{1},D_{2}\in\Z[X(K)]^0$.
We view $r(D_{k})$ as in Remark~\ref{rem:phi-via-laplacian}:
as an element of $\Div(\Gamma)_{\R}^{\vee}$ defined by
$r(D_{k})(C_{i})=\overline{D_{k}}\cdot C_{i}$, and as the corresponding
element of $\Div^{0}(\Gamma)_{\R}$.

Write $\Phi(D_{1})=\sum_{i}a_{i}C_{i}$.
Then
\begin{align}
(\Phi(D_{1})\cdot\overline{D_{2}})
   &=\sum_{i}a_{i}(C_{i}\cdot\overline{D_{2}})\\
   &=\sum_{i}a_{i}\,r(D_{2})(C_{i})\\
   &=r(D_{2})(\Phi(D_{1})),
\end{align}
by definition of $r(D_{2})$ as a functional.
Since $r(D_{2})=M(\Phi(D_{2}))$,
\begin{align}
r(D_{2})(\Phi(D_{1}))&=M(\Phi(D_{2}))(\Phi(D_{1}))\\
        &=\Phi(D_{2})\cdot\Phi(D_{1})\\
        &=\Phi(D_{1})\cdot\Phi(D_{2}),
\end{align}
by symmetry of the intersection pairing.
By Definition~\ref{defn:local} and \eqref{local height},
\begin{align}
j_{v}(D_{1},D_{2})&=\beta(\Phi(D_{1})\cdot\overline{D_{2}})\\
        &=\beta\,r(D_{2})(\Phi(D_{1}))\\
        &=\beta\,\Phi(D_{1})\cdot\Phi(D_{2}).
\end{align}

Let $g_\mu$ be the function of the proposition, with
$L_{y}g_\mu(x,y)=\delta_{x}(y)-\mu(y)$ and $\sum_{y}g_\mu(x,y)\mu(y)=0$,
$L=-M$, extended bilinearly to
$\Div(\Gamma)_{\R}\times\Div(\Gamma)_{\R}$.
For $D=\sum_{x}n_{x}x\in \Div^0(\Gamma)_\R$, the linear combination
$g_\mu(D,y)=\sum_{x}n_{x}g_\mu(x,y)$ satisfies
$\sum_{y}g_\mu(D,y)\mu(y)=0$ and
\begin{equation}
L_{y}g_\mu(D,y)=\sum_{x}n_{x}\Bigl(\delta_{x}(y)-\mu(y)\Bigr) = D(y).
\end{equation}
Hence $M_{y}g_\mu(D,y)=-D(y)$.
Since $r(D_1) \in \Div^0(\Gamma)_\R$, we have
    \begin{equation} 
    M_{y}(-g_\mu(r(D_{1}),y))=r(D_{1})(y). 
    \end{equation}
The unique solution $u \in \Div^0_\mu(\Gamma)_\R$ of $M(u)=r(D_{1})$ is $\Phi(D_{1})$ by
Remark~\ref{rem:phi-via-laplacian}.
Therefore
    \begin{equation} 
    \sum_i -g_\mu(r(D_{1}),C_i)C_i =\Phi(D_{1}) 
    \end{equation}
as elements of
$\Div^{0}(\Gamma)_{\R}$, and consequently,
\begin{align}
-g_\mu(r(D_{1}),r(D_{2}))
   &=\sum_{y}-g_\mu(r(D_{1}),y)\,r(D_{2})(y)\\
   &=r(D_{2})(\Phi(D_{1}))\\
   &=\Phi(D_{1})\cdot\Phi(D_{2}).
\end{align}

Combining with the previous formula,
\begin{equation}
j_{v}(D_{1},D_{2})=\beta\,\Phi(D_{1})\cdot\Phi(D_{2})
                 =-\beta\,g_\mu(r(D_{1}),r(D_{2})).
\end{equation}
\end{proof}

\end{aiblock}
\begin{humanblock}
\begin{rem}\label{rem:changing-mu}
While a different choice of $\mu$ will lead to a different choice of $\Phi(D_1)$, the difference will be a rational multiple of $\cX_\F$, and so the functional $\Div(\Gamma)_\R^\vee$ given by pairing against $\Phi(D_1)$ is independent of the choice of $\mu$. Hence, the value of $j_v(D_1,D_2)$ for $D_1,D_2 \in \Z[X(K)]^0$ is independent of this choice, as well.

On the Green's function side, a different choice $\lambda$ of $\mu$ gives a $g_\lambda$ which is generally distinct from $g_\mu$. We briefly analyze the difference. Let $C(x,y) = g_\lambda(x,y) - g_\mu(x,y)$. Then
    \begin{equation} 
    L_yC(x,y) = \mu(y) - \lambda(y) 
    \end{equation}
is independent of $x$. So if $z \in V(\Gamma)$ is fixed,
then
    \begin{equation} 
    L_y(C(x,y) - C(z,y)) = 0, 
    \end{equation}
and so $C(x,y) - C(z,y)$ is constant with respect to $y$ (see Lemma \ref{lem:intersection} and Remark \ref{rem:phi-via-laplacian}).
Therefore,
    \begin{equation} 
    C(x,y) - C(z,y) = C(x,z)-C(z,z). 
    \end{equation}
As $g_\mu$ and $g_\lambda$ are both symmetric, $C$ is symmetric, and
    \begin{equation} 
    C(x,y) = C(y,z) + C(x,z) - C(z,z). 
    \end{equation}
Now suppose we have $E_1,E_2 \in \Div^0(\Gamma)_\R$:
    \begin{equation} 
    E_1 = \sum_i n_i C_i,\qquad E_2 
    = \sum_j m_j C_j,\qquad \sum_i n_i 
    = \sum_j m_j = 0. 
    \end{equation}
Then letting $C$ denote its bilinear extension,
    \begin{align}
    C(E_1,E_2) =& \sum_{i,j} n_im_jC(C_i,C_j) \\
    =& \sum_{i,j}n_im_j(C(C_i,z) + C(C_j,z) - C(z,z)) \\
    \begin{split}
    =& \left(\sum_i n_iC(C_i,z)\sum_j m_j\right) + \left(\sum_jC(C_j,z) m_j\sum_i n_i\right) 
    - \left(\sum_jm_j\right)\left(\sum_i n_i\right) 
    \end{split}
    \\
    =& 0. 
    \end{align}
Therefore, $g_\mu$ and $g_\lambda$ are equal as bilinear forms on $\Div^0(\Gamma)_\R$.
\end{rem}
\end{humanblock}

\begin{aiblock}
Thus \eqref{local height} is the decomposition of the local N\'eron height into a finite part $i_{v}$ and a ``tropical'' part $j_{v}$, with $j_{v}$ essentially computed by the Green's function on the core graph. No multiplicities appear because $\cX_{\F}$ is reduced by the semistable hypothesis.
\end{aiblock}

\section{Statement and proof of the main result}\label{main}

\begin{humanblock}
We maintain the notation of the previous section. We now construct a graph $G$ from the local model $\cX$.
Let $\cX^{\sm}$ denote the smooth locus of $\cX$ (i.e. the complement of the points of intersection between $C_i$ and $C_j$ for $i\neq j$).
\begin{defn}
The \emph{bulk graph} $G$ is constructed as follows.
\begin{enumerate}
    \item We let $\Gamma_0 = \Gamma$ (we refer to this as the \emph{core graph}).
    \item We let $\Gamma_1$ be the graph whose vertices are $V(\Gamma_1) = V(\Gamma_0) \cup \cX(\F)$, and whose edges are the edges of $\Gamma_0$, together with an edge from $x \in \cX^\sm(\F)$ to the vertex of $\Gamma_0$ corresponding to the unique component of $\cX_\F$ containing $x$.
    \item Inductively, for $R \ge 1$, we let $\Gamma_{R+1}$ be the (finite) graph whose vertices are
        \begin{equation} 
        V(\Gamma_{R+1}) 
        = V(\Gamma_R) \cup \cX^\sm(\cO/\frakm^{R+1}) 
        \end{equation}
    and whose edges are the edges of $\Gamma_R$, together with an edge from $x \in \cX^\sm(\cO/\frakm^{R+1})$ to the image of $x$ in $\cX^\sm(\cO/\frakm^R)$ (a vertex of $\Gamma_R$). In particular, $\Gamma_R$ is a subgraph of $\Gamma_{R+1}$ for all $R \ge 0$.
\end{enumerate} 
Then $G$ is the infinite rising union of the graphs $\Gamma_R$.
    \begin{equation} 
    G = \bigcup_{R=0}^\infty \Gamma_R. 
    \end{equation}
We refer to $\Gamma_R$ as the \emph{finite cutoff graph at distance $R$.}
\end{defn}

\begin{defn}\label{defn:distance}
Given $v \in V(G)$, we write
    \begin{equation} 
    d(v) = \min\{R \ge 0 : v \in V(\Gamma_R)\}. 
    \end{equation}
We call $d(v)$ the \emph{distance} of $v$. For any integer $R \ge 0$, we write $v_R$ for the projection of $v$ onto $\Gamma_R$. Thus, $v_R = v$ if and only if $R \ge d(v)$.
\end{defn}

\begin{defn}\label{defn:G-trees}
Let $r : V(G) \to V(\Gamma)$ be the natural retraction induced by the retractions $\Gamma_R \to \Gamma_0 = \Gamma$.
For each $c \in V(\Gamma)$, we let
    \begin{equation} 
    T_c = \{v \in V(G) : r(v) = c\}. 
    \end{equation}
More generally, for any $v \in V(G)$, we let
    \begin{equation} 
    T_v = \left\{ w \in \bigcup_{R \ge d(v)} V(\Gamma_R) : w_{d(v)} = v \right\} \subseteq V(G), 
    \end{equation}
where $w_{d(v)}$ is the projection of $w$ onto $V(\Gamma_R)$ where $R = d(v)$ (see Definition \ref{defn:distance}).
By abuse of terminology (since $T_v$ is only a vertex set), we refer to $T_v$ as the \emph{tree rooted at $v$}.
\end{defn}
\begin{rem}\label{rem:G-trees}
Evidently, $G$ is built from $\Gamma$ by attaching the infinite rooted tree with vertices $T_x$ for each $x \in \cX^{\sm}(\F)$. While $G$ is infinite, we note that $G$ is \emph{locally finite}, meaning that every vertex has only finitely many adjacent vertices.
\end{rem}

\begin{defn}\label{defn:boundary}
The \emph{boundary} $\partial G$ of $G$ is the set of non-backtracking semi-infinite rays on $G$ that start on the core graph and are not contained in $\Gamma_{R-1}$ after the $R$th step. In other words, the projective limit
    \begin{equation} 
    \partial G = \varprojlim_{R \ge 0} (V(\Gamma_{R+1}) - V(\Gamma_R)) \cong \varprojlim_R \cX^\sm(\cO/\frakm^R) 
    \end{equation}
under the natural retraction maps $\Gamma_{R+1} \to \Gamma_R$. Equivalently, these are sequences
    \begin{equation} 
    v_0,v_1,v_2,\dots 
    \end{equation}
with $v_0 \in V(\Gamma_0)$ and $v_{R+1} \in V(\Gamma_{R+1}) - V(\Gamma_{R})$ such that $v_{R+1}$ retracts to $v_R$ for all $R \ge 0$.

There is a natural identification $\partial G = \cX(\cO) = \cX(K) \cong X(K)$ by Hensel lifting.
\end{defn}

\begin{defn}\label{defn:boundary-of-tree}
For any $v \in V(G)$, the \emph{boundary of the tree $T_v$ is}
    \begin{equation} 
    \partial T_v = \{z \in \partial G : z_{d(v)} 
    = v\}. 
    \end{equation}
\end{defn}

\begin{rem}
From the point of view of the et\'ale topology, the boundary should be thought of as 2-dimensional. 
String vertex operator insertions are always on the boundary.
\end{rem}

\begin{defn}\label{rem:profinite-trees}
Consider the projective limit
    \begin{equation} 
    \Gamma_\infty = \varprojlim_R \Gamma_R. 
    \end{equation}
under the retraction maps $\Gamma_{R+1} \to \Gamma_R$. A vertex $v \in V(\Gamma_\infty)$ satisfies exactly one of the following:
\begin{enumerate}
    \item If $v_{R+1} = v_R \in \Gamma_{R+1}$ for some $R \ge 0$, then $v_{R+1} \in V(\Gamma_R)$, and so $v_{R'} \in V(\Gamma_R)$ for all $R' \ge R$. We defined the \emph{distance} of $v$ to be
    \begin{equation} 
    d(v) = \min\{R : v_{R+1} = v_R \}. 
    \end{equation}
    Then we may view
        \begin{equation} 
        v \in V(\Gamma_{d(v)}) \subseteq V(G), \qquad d(v) = \min\{R : v \in V(\Gamma_R)\}. 
        \end{equation}
    In other words, $d(v)$ is the distance from $v$ to the core graph $\Gamma$ (c.f. \cite[3.1.3]{CMZ1989}).
    \item If $v_{R+1} \neq v_R$ for all $R \ge 1$, then by Definition \ref{defn:boundary}, we have $v \in \partial G$ is in the boundary, and we write
        \begin{equation} 
        d(v) = \infty. 
        \end{equation}
\end{enumerate}
For $v \in \Gamma_\infty$ and $R \ge 0$ an integer, we write $v_R \in V(\Gamma_R)$ for the image of $v$.
\end{defn}
\noindent Therefore, we have
    \begin{equation} 
    V(\Gamma_\infty) = V(G) \sqcup \partial G. 
    \end{equation}

\begin{defn}\label{defn:common-ancenstor-depth}
For $v,w \in V(\Gamma_\infty)$, we define the \emph{common ancestor depth} of $v$ and $w$ to be
    \begin{equation} 
    \langle v,w\rangle = 
    \begin{cases}
    \min\big\{d(v),d(w),\max\{R \ge 0: v_R = w_R\}\big\} & r(v) = r(w), \\
    0 & r(v) \neq r(w).
    \end{cases}. 
    \end{equation}
\end{defn}
\begin{rem}\label{rem:common-ancestor-depth-explained}
In particular, $\langle v,w\rangle = \langle w,v\rangle$. Furthermore:

\begin{enumerate}
    \item If $v,w \in V(G)$ and $v \in T_w$, then $\max\{R \ge 0 : v_R = w_R\} \ge d(v) \ge d(w)$, so 
        \begin{equation} 
        \langle v,w\rangle = d(w). 
        \end{equation}
    \item If $v,w \in V(G)$ with $r(v) = r(w)$, but $v \not\in T_w$ and $w \not\in T_v$, then $d(v),d(w) > \max\{R \ge 0: v_R = w_R\}$, so
        \begin{equation} 
        \langle v,w\rangle = \max\{R \ge 0 : v_R = w_R \}. 
        \end{equation}
    \item Combining the above two for $v,w \in V(G)$, if $r(v) = r(w)$, then $\langle v,w\rangle$ is \emph{the distance from $\Gamma$ to the unique non-backtracking path from $v$ to $w$}. If $r(v) \neq r(w)$, then $\langle v,w\rangle = 0$ by definition.
    \item If $v,w \in \partial G$, then
        \begin{equation} 
        \langle v,w\rangle = \begin{cases}
            \max\{R \ge 0 : v_R = w_R\} & r(v) = r(w),\\
            0 & r(v) \neq r(w).
        \end{cases} 
        \end{equation}
    If $v=w$, then $\langle v,w\rangle = \infty$.
\end{enumerate}
\end{rem}

We equip $V(\Gamma_\infty)$ with the induced profinite topology. With the subspace topology on $V(G)$, a function is locally constant on $V(G)$ if and only if it factors through some $V(\Gamma_R)$, if and only if it extends to a locally constant function on $X(K)$.

\begin{defn}\label{defn:normal-derivative}(c.f. \cite[3.1.6]{CMZ1989})
Let $\phi : V(G) \to \R$ be an arbitrary function. The \emph{normal derivative} of $\phi$ at $v \in \partial G$ is
    \begin{equation} 
    \partial_n \phi(v) = \lim_{R\to \infty}(\phi(v_{R+1})-\phi(v_R))q^{R}, 
    \end{equation}
provided this limit exists.
\end{defn}

\begin{rem}\label{rem:boundary-derivative-vs-continuity}
Note that if $\phi : V(\Gamma) \to \R$ is locally constant (in the manner described just before Definition \ref{defn:normal-derivative}), then $\phi$ has zero normal derivative.

In general, if $\partial_n\phi(v)$ exists for some $v \in \partial G$, then the limit $\lim_{R \to \infty} \phi(v_R)$ exists.
\end{rem}

The following Lemma shows that Definition \ref{defn:normal-derivative} agrees with the definition in \cite[\S 3]{CMZ1989}.
\begin{lem}\label{lem:normal-derivative-zero}
Suppose that $\phi : V(G) \to \R$ is an arbitrary function such that $\partial_n \phi(v)$ exists for all $v \in \partial G$ (in particular, $\phi(v)$ is well-defined). Then $\partial_n \phi(v) = 0$ if and only if
    \begin{equation} 
    \lim_{R\to \infty} (\phi(v) - \phi(v_R))q^R = 0. 
    \end{equation}
\end{lem}
  
\end{humanblock}
\begin{aiblock}
\begin{proof}
Fix $v\in\partial G$.
Since $\partial_{n}\phi(v)=\lim_{R}(\phi(v_{R+1})-\phi(v_{R}))q^{R}$
exists, $(\phi(v_{R+1})-\phi(v_{R}))q^{R}$ is bounded.
As $q\ge2$, $(\phi(v_{R+1})-\phi(v_{R}))$ is summable,
so $\phi(v_{R})$ is Cauchy, $\phi(v)=\lim_{R}\phi(v_{R})$ exists,
as in Remark \ref{rem:boundary-derivative-vs-continuity}, and
\begin{equation} 
\phi(v)-\phi(v_{R})=\sum_{k\ge R}(\phi(v_{k+1})-\phi(v_{k})). 
\end{equation}

Now
\begin{equation} 
(\phi(v_{R+1})-\phi(v_{R}))q^{R}
   = (\phi(v)-\phi(v_{R}))q^{R}-q^{-1}(\phi(v)-\phi(v_{R+1}))q^{R+1}, 
\end{equation}
so $\lim_{R}(\phi(v)-\phi(v_{R}))q^{R}=0$ implies
$\lim_{R}(\phi(v_{R+1})-\phi(v_{R}))q^{R}=0$, i.e.\ $\partial_{n}\phi(v)=0$.

Conversely, if $\partial_{n}\phi(v)=0$, given $\varepsilon>0$ choose
$R_{1}$ with $|(\phi(v_{k+1})-\phi(v_{k}))q^{k}|<\varepsilon(q-1)/q$
for $k\ge R_{1}$.  Then for $R\ge R_{1}$,
\begin{equation} 
|(\phi(v)-\phi(v_{R}))|q^{R}
   \le\sum_{k\ge R}|(\phi(v_{k+1})-\phi(v_{k}))q^{k}|q^{R-k}
   <\varepsilon\frac{q-1}{q}\sum_{j\ge0}q^{-j}=\varepsilon, 
\end{equation}
since $\sum_{j\ge0}q^{-j}=q/(q-1)$.
Hence $\lim_{R}(\phi(v)-\phi(v_{R}))q^{R}=0$.
\end{proof}
\end{aiblock}
\begin{humanblock}

\begin{defn}\label{defn:Neumann-boundary-condition}
When $\phi : V(G) \to \R$ satisfies $\partial_n \phi(v) = 0$ for all $v \in \partial G$, we say that the \emph{Neumann boundary condition} is satisfied by $\phi$.
\end{defn}

We now define the string action in our setting.

\begin{defn}\label{defn:bulk}
The \emph{massless free scalar Boson action} on the graph $G$ is defined as the string worldsheet action in the bulk: for $\phi$ a function on $G$,
\begin{equation}\label{bulk}
S(\phi) = \frac{1}{2\beta}\sum_{x\in G}\phi(x)L\phi(x),
\end{equation}
where $\beta = \log(q)/[K:\Q_p]$ as in Section \ref{sec:preliminaries} and $L$ denotes the positive semidefinite graph Laplacian of the graph $G$ (as in Section \ref{sec:preliminaries})
\end{defn}
\begin{rem}\label{rem:copies-of-scalar-field}
There should be $d$ copies of the scalar field, where $d$ is the dimension of the spacetime. But we only consider one scalar field in this paper. 
\end{rem}

\begin{rem}
There are a few reasons/motivations for Definition~\ref{defn:bulk}:
\begin{enumerate}
\item This definition is a uniform generalization from the known cases of the projective line/Bruhat-Tits tree (\cite{Z1989}), and the Mumford curves (\cite{CMZ1989}), where it is the Dirichlet energy on the worldsheet graph.
\footnote{
Given that the subgraph $\Gamma$ and the rest of $G$ are constructed in different ways, one might wonder
why the string action does not distinguish them.
One may take a minimal SNC regular projective model
and view the resulting graph $G$ as coming from type II and type III points 
of the Berkovich space of the curve $X$,
which is constructed in terms of seminorms
that depend only on the curve but not its integral model.
In other words, from a Berkovich space point of view,
the graph $G$ is constructed from a single rule 
which does not distinguish $\Gamma$ and the rest of $G$. 
When the model is not necessarily semistable,
the edges of the Berkovich space come with nontrivial lengths,
which translates into edge weights of our graph $G$.}

\item Under the flat gauge, the Archimedean Bosonic string worldsheet action looks identical on any local patch of the worldsheet.
The same is true here: if we have two regions of two graphs which are isomorphic,
then our string actions are locally identical when restricting to these two regions.
For this, a definition of the string worldsheet action on any curve at any place is needed. 
\end{enumerate}
\end{rem}

In non-Archimedean string theory, 
a fundamental ingredient in computing scattering amplitudes is the so-called Neumann function.
One can see e.g. Section 3 of \cite{CMZ1989} to understand how the Neumann function comes about from the string worldsheet action, for computing string amplitudes.
\begin{defn}\label{defn:bulk-neumann}(c.f. \cite[3.1.20]{CMZ1989})
A \emph{Neumann function} on the graph $G$ is a function
    \begin{equation} 
    N : V(G) \times V(G) \to \R 
    \end{equation}
satisfying the following three properties:
\begin{enumerate}[label=\arabic*)]
    \item For all $u,v \in V(G)$, we have
        \begin{equation} 
        N(u,v)=N(v,u). 
        \end{equation}
    \item The normal derivative on the boundary (as in Definition~\ref{defn:normal-derivative}) is zero:
        \begin{equation} 
        \partial_{n,u}N(u,v) = 0 
        \end{equation}
    \item The Poisson equation is satisfied (see Remark \ref{rem:laplacian}):
    \begin{equation}
        L_uN(u,v) = \sum_{z} L(u,z)N(z,v) =\delta_v(u)-\mu(u),
    \end{equation}
    where $L_u$ denotes the Laplacian in the $u$-coordinate, and the measure $\mu : V(\Gamma) \to \R$ is extended to $G$ by zero (so $\mu(u) = 0$ unless $u \in V(\Gamma_0) = V(\Gamma)$). Note that $L_u N(u,v)$ is defined, as only finitely many vertices of $G$ are adjacent to $u$.

\end{enumerate}
\end{defn}
\end{humanblock}

\begin{aiblock}

\begin{lem}\label{lem:normal-derivative-implications}
Let $w \in V(G)$ and let $h : V(G) \to \R$ be a function such that
    \begin{equation} 
    Lh|_{(T_w - \{w\})} \equiv 0\qquad\text{and}\qquad \partial_nh|_{\partial T_w} \equiv 0 
    \end{equation}
(see Definition~\ref{defn:boundary-of-tree}).
Then $h$ is constant on $T_w$. In particular, if
    \begin{equation} 
    Lh \equiv 0\qquad\text{and}\qquad \partial_n h\equiv 0, 
    \end{equation}
then $h$ is constant on all trees $T_c$ for $c \in V(\Gamma)$.
\end{lem}
\begin{proof}
Recall that the set of \emph{children} of $v \in V(G)$ is
\begin{equation}
\operatorname{ch}(v)=\{v'\in V(\Gamma_{d(v)+1}):
v'_{d(v)}=v\} = T_v \cap V(\Gamma_{d(v)+1}).
\end{equation}
Since $\cX^{\rm sm}\to\spec\cO$
is smooth of relative dimension one, the fiber of
    \begin{equation} 
    \cX^{\sm}(\cO/\frakm^{R+1}) \to \cX^{\sm}(\cO/\frakm^R) 
    \end{equation}
is an $\mathbf{A}^{1}_{\F}$-torsor, hence $|\operatorname{ch}(v)|=q=|\F|$ when $d(v) \ge 1$ (i.e. $v\in T_w - \{w\}$).
For such $v$, we will also denote by $r_1(v)$ the \emph{parent} of $v$:
    \begin{equation} 
    r_1(v) = v_{d(v)-1} 
    \end{equation}
(i.e. ``moving 1 step closer to the core'').
\begin{equation}
Lh(v)=(h(v)-h(r_1(v)))+\sum_{w\in\operatorname{ch}(v)}(h(v)-h(w)).
\end{equation}
Put $\Delta(v)=h(v)-h(r_1(v))$ for any $v \in T_w - \{w\}$.  $Lh(v)=0$ gives
\begin{equation}\label{eq:flux1}
\Delta(v)=\sum_{v'\in\operatorname{ch}(v)}[h(v')-h(r_1(v'))]
        =\sum_{v'\in\operatorname{ch}(v)}\Delta(v').
\end{equation}
In particular $\sum_{v'\in\operatorname{ch}(v)}\Delta(v')=\Delta(v)$.

Assume $\Delta(v)\neq0$ for some $v\in T_w - \{w\}$. We show that the Neumann boundary condition (Definition~\ref{defn:Neumann-boundary-condition}) is violated.
By \eqref{eq:flux1},
\begin{equation} 
|\Delta(v)|\le\sum_{v'\in\operatorname{ch}
(v)}|\Delta(v')|
\le q\max_{v'\in\operatorname{ch}(v)}|\Delta(v')|. 
\end{equation}
Hence there is $v'\in\operatorname{ch}(v)$ with
$|\Delta(v')|\ge q^{-1}|\Delta(v)|$.  Inductively, we form an infinite ray, hence $z = (z_R)_{R \ge 0} \in \partial G$ such that $z_{d(v)} = v$ and for $R \ge d(v),$
    \begin{equation} 
    |\Delta(z_R)| \ge q^{-(R-d(v))}|\Delta(v)|. 
    \end{equation}
Therefore, for all $R \ge d(v)$,
    \begin{equation}\label{eqn:key-estimate}
    (h(z_{R+1}) - h(z_R))q^R = |\Delta(z_{R+1})|q^R \ge |\Delta(v)|q^{d(v)-1} > 0.
    \end{equation}
This contradicts $\partial_{n}h(z)=0$.
Thus $\Delta(v)=0$ for every $v\in T_w - \{w\}$. In particular, for every $v \in T_w$, we have $\Delta(v) = 0$, and so
    \begin{equation} 
    h(v) = h(w) 
    \end{equation}
for all $v \in T_w$.
\end{proof}

\begin{prop}\label{prop:NeumannUnique}
If $N_{1},N_{2}:V(G)\times V(G)\to\R$ satisfy Definition~\ref{defn:bulk-neumann},
then $N_{1}-N_{2}$ is constant on $V(G)\times V(G)$.
In particular $N\mapsto N+C$, $C\in\R$, preserves
1)–3) of Definition~\ref{defn:bulk-neumann}, and imposing
\begin{equation}
\sum_{x\in V(\Gamma)}\mu(x)N(x,y)=0\qquad\forall\,y\in V(G)
\end{equation}
makes the Neumann function unique.
\end{prop}
\begin{proof}
Put $H=N_{1}-N_{2}$.  Fix $v_{0}\in V(G)$ and
$h(u)=H(u,v_{0})$.  $L_{u}N_{i}(u,v_{0})$ is defined because every
vertex of $G$ has finitely many neighbors by Remark~\ref{rem:G-trees},
and $L_{u}N_{i}(u,v_{0})=\delta_{v_0}(u)-\mu(u)$ by 3).
Hence the right–hand side cancels in the difference,
\begin{equation}
L_{u}h(u)=0\qquad\forall\,u\in V(G).
\end{equation}
By the Neumann boundary condition, $\partial_{n,u}H(u,v_{0})$ exists and is $0$ for every
$u\in\partial G$; therefore $\partial_{n}h(u)$ exists and
$\partial_{n}h(u)=0$ for all $u\in\partial G$.  By Lemma~\ref{lem:normal-derivative-implications}, $h$ is constant on $T_c$ for each $c \in V(\Gamma)$, equal to $h(c)$.

Now let $c\in V(\Gamma)$.  Its $G$-neighbors are its
$\Gamma$-neighbors and the roots $y$ with $r(y)=c$.  For the latter
$h(c)-h(y)=0$ by the previous paragraph, so
\begin{equation}
Lh(c)=\sum_{\substack{w\sim c\\ w\in V(\Gamma)}}(h(c)-h(w))
      =L_{\Gamma}h(c),
\end{equation}
where $L_{\Gamma}$ is the Laplacian of the finite core graph.
$Lh=0$ gives $L_{\Gamma}h=0$ on $V(\Gamma)$.  By Lemma~\ref{lem:intersection}
and Remark~\ref{rem:phi-via-laplacian}, $\Gamma$ is connected and
$\ker L_{\Gamma}$ is spanned by constants.  Hence $h$ is constant on
$V(\Gamma)$ and therefore constant on all of $V(G)$.

Applied to $h(u)=H(u,v_{0})$, we obtain $H(u,v_{0})=c(v_{0})$ independent
of $u$.  By symmetry 1) of Definition~\ref{defn:bulk-neumann},
\begin{equation}
c(v_{0})=N_{1}(u,v_{0})-N_{2}(u,v_{0})
        =N_{1}(v_{0},u)-N_{2}(v_{0},u)=c(u)
\end{equation}
for all $u,v_{0}$.  Hence $c$ is independent of its argument; there exists
$C\in\R$ with $N_{1}=N_{2}+C$.

Conversely, a constant has $L C=0$ and, being locally constant on
$V(G)$ in the profinite topology, $\partial_{n}C=0$ by
Remark~\ref{rem:boundary-derivative-vs-continuity}, so $N+C$ satisfies
1)–3) if $N$ does.  If $\sum_{x}\mu(x)N(x,y)=0$, then
$0=\sum_{x}\mu(x)(N(x,y)+C)=C$ because $\sum\mu=1$, whence $C=0$.
This gives uniqueness under the usual $\mu$-normalisation, and
uniqueness up to additive constant in general.
\end{proof}
\end{aiblock}

\begin{humanblock}

\begin{prop}\label{prop:Neumann-formula}
Let $N$ be as in Proposition \ref{prop:NeumannUnique}. Then for $v,w \in V(G)$, in the notation of Definition \ref{defn:common-ancenstor-depth},
    \begin{equation} 
    N(v,w) = \langle v,w\rangle + g_\mu(r(v),r(w)). 
    \end{equation}
\end{prop}

\begin{proof}
We verify that the function
\begin{equation}
N_{0}(v,w):=g_{\mu}(r(v),r(w))+\langle v,w\rangle,\quad v,w\in V(G),
\end{equation}
satisfies Definition \ref{defn:bulk-neumann}.
By Proposition \ref{prop:NeumannUnique} any other solution differs
by a constant, and the $\mu$--normalisation fixes the constant.

\textbf{Symmetry:} $g_{\mu}$ is symmetric by Definition
\ref{defn:greens-function} and $\langle v,w\rangle=\langle w,v\rangle$
from Definition~\ref{defn:common-ancenstor-depth}, so $N_{0}(v,w)=N_{0}(w,v)$.

\textbf{Neumann boundary condition:}
Fix $v\in V(G)$. Consider $j(u)=g_{\mu}(r(u),r(v))$ for $u \in V(G)$. Then $j(u)$ is clearly constant on any ray through $u$. Since $u$ is arbitrary, $j$ is constant on any ray, and  
    \begin{equation}\label{eqn:Neumann-boundary-g}
        \partial_{n,u}g_\mu(r(u),r(v)) = 0.
    \end{equation} 

If $v \in T_w$ (i.e. $T_v \subseteq T_w$), then for any $u \in T_v$, we have $u \in T_w$, so
    \begin{equation} 
    \langle u,w\rangle = d(w) 
    = \langle v,w\rangle, 
    \end{equation}
so $\langle \cdot, w\rangle$ is constant on $T_v$.
If $T_v \cap T_w = \emptyset$, then for any $u \in T_v$,
    \begin{equation} 
    \langle u,w\rangle = \langle v,w\rangle. 
    \end{equation}
Hence $\langle \cdot,w\rangle$ is constant on trees $T_v$ which are disjoint from $T_w$.

Since every ray passes through either a subtree of $T_w$ or a tree not containing $w$, we conclude that $\langle \cdot ,w\rangle$ is eventually constant on rays, and so
    \begin{equation}\label{eqn:Neumann-boundary-intersection}
         \partial_{n,u}\langle u,v\rangle = 0.
    \end{equation}

Putting Equations \ref{eqn:Neumann-boundary-g} and \ref{eqn:Neumann-boundary-intersection} together,
\begin{equation}
\partial_{n,u}N_{0}(u,v)=0\quad\forall\,u\in\partial G.
\end{equation}

\textbf{Poisson equation:} 
If $u\notin V(\Gamma)$ then $g_\mu(r(u'),r(v)) = g_\mu(r(u),r(v))$ for any $u'$ adjacent to $u$. Then  
    \begin{equation} 
    L_ug_\mu(r(u),r(v)) = 0 = \delta_{r(v)}(u) - \mu(u), 
    \end{equation}
since $\delta_{r(v)}$ and $\mu$ are both supported only on $V(\Gamma)$.

If $u\in V(\Gamma)$, for any $u' \in \ch(u)$, we have 
    \begin{equation} 
    g_\mu(r(u'),r(v)) = g_\mu(r(u),r(v)), 
    \end{equation}
and so
    \begin{equation} 
    L_u g_\mu(r(u),r(v)) = \sum_{\substack{u' \in V(\Gamma)\\u' \sim u}}[g_\mu(u,r(v)) - g_\mu(u',r(v))] = L_{\Gamma,u}g_\mu(u,r(v)). 
    \end{equation}
By Definition \ref{defn:greens-function}, we have
    \begin{equation} 
    L_{\Gamma,u}g_{\mu}(u,r(v))=\delta_{r(v)}(u)-\mu(u). 
    \end{equation}

Combining the above, we obtain, for all $u \in V(G)$,
\begin{equation}\label{eq:Lg}
 L_u g_\mu(r(u),r(v)) = \delta_{r(v)}(u) - \mu(u).
\end{equation}

Now fix $v$, and let $f_{v}(u)=\langle u,v\rangle$, $R=d(v)$, and $c=r(v)$.
We will show that
    \begin{equation}\label{eq:Lbracket}
         Lf_v = \delta_v(u) - \delta_{r(v)}(u).
    \end{equation}
If $v\in V(\Gamma)$ then $v = r(v)$ and the above is obvious.
We may then assume $R\ge1$. Let $u\in V(G)$.

\begin{enumerate}
\item If $u=v$, then $f_{v}(v)=R$, $f_{v}(r_{1}(v))=R-1$, and for every
$w\in\operatorname{ch}(v)$, $w\in T_{v}$ so
$f_{v}(w)=R$. 
Hence
\begin{equation}
Lf_{v}(v)=(f_{v}(v)-f_{v}(r_{1}(v))) = 1 = \delta_v(u) - \delta_{r(v)}(u).
\end{equation}

\item If $u \in \Gamma$ and $u = r(v)$, then $f_{v}(c)=0$. If $u'$ is adjacent to $r(v)$, $\langle u',v\rangle \neq 0$, then we must have $d(u') = 1$ and $v \in T_{u'}$, which occurs for only one value of $u'$. Hence $Lf_{v}(r(v))=-1 = \delta_{v}(u) - \delta_{r(v)}(u)$.

\item If $u \in V(\Gamma)$ and $u \neq r(v)$, then for all vertices $u'$ adjacent to $u$, we have $f_v(u') = 0$, and so $Lf_v(u) = 0 = \delta_v(u) - \delta_{r(v)}(u)$.

\item If $u \notin V(\Gamma)$, and $u \neq v$, then for all vertices $u'$ adjacent to $u$, we have $\langle u',v\rangle \neq \langle u,v\rangle$ only when $u$ is an ancestor of $v$, so $\langle u,v\rangle = d(u)$. However, in this case, the parent $r_1(u)$ and the child of $u$ which is an ancestor of $v$ have $d(u')$ equal to $d(u)-1$ and $d(u)+1$, respectively. So $Lf_v(u) = 0 = \delta_v(u) - \delta_{r(v)}(u)$.
\end{enumerate}

Hence for every $v \in V(G)$, Equation \eqref{eq:Lbracket} holds uniformly. Combining \eqref{eq:Lg} and \eqref{eq:Lbracket},
\begin{align}
L_{u}N_0(u,v) &= L_ug_\mu(r(u),r(v)) + L_uf_v(u)  
\\ &= (\delta_{r(v)}(u) - \mu(u)) + (\delta_v(u) - \delta_{r(v)}(u) 
\\ &= \delta_v(u) - \mu(u).
\end{align}

Thus, $N_0$ satisfies Definition \ref{defn:bulk-neumann}.

Finally $\sum_{x\in V(\Gamma)}\mu(x)N_{0}(x,y)=0$ for all $y$, because
$\sum_{x}\mu(x)g_{\mu}(x,r(y))=0$ by Definition
\ref{defn:greens-function} and $\langle x,y\rangle=0$ for
$x\in V(\Gamma)$. 
By Proposition \ref{prop:NeumannUnique}, we conclude that $N = N_0$.
\end{proof}

\end{humanblock}
\begin{aiblock}
As a consequence of Definition \ref{defn:bulk-neumann} and Definition \ref{defn:normal-derivative}, the Neumann function has a well-defined asymptotic boundary limit. In other words, $N : V(G) \times V(G) \to \R$ extends to a function
    \begin{equation} 
    N_\infty : X(K) \times X(K) \to \R. 
    \end{equation}

\begin{defn}\label{defn:two-point}
The \emph{degree zero string two-point function}
    \begin{equation} 
    N_0 : \Z[X(K)]^0 \times \Z[X(K)]^0 \to \R 
    \end{equation}
is defined by
    \begin{equation} 
    N_0(D,E) = \beta\sum_{x,y \in X(K)} v_x(D)v_y(E)N_\infty(x,y), 
    \end{equation}
where $\beta = \log(q)/[K:\Q_p]$ as in Section \ref{sec:preliminaries}.
In other words, $N_0$ is $\beta$ times the restriction to $\Z[X(K)]^0$ of the natural bilinear extension of $N_\infty$ to $\Z[X(K)]^0$.
\end{defn}

We now state our main result.

\begin{thm}\label{M}
The degree zero string two-point function agrees with the N\'eron-Tate local height pairing on $X$. That is, for any $D,E \in \Z[X(K)]^0$ with disjoint support, we have 
\begin{equation}
    h(D,E)= - N_0(D,E).
\end{equation}
\end{thm}

\begin{proof}

Definition \ref{defn:boundary} identifies
    \begin{equation} 
    \partial G=X(K)=\cX^{\sm}(\cO) = \varprojlim_R \cX^{\sm}(\cO/\frakm^R).
    \end{equation}
For $x\neq y$ in $\partial G$, the sequences $r(x_{R})=r(x)$ and
$r(y_{S})=r(y)$ are constant for $R,S \ge 0$, and for $R,S \gg 0$, the values
$\langle x_R,y_S\rangle$ stabilize to
    \begin{equation} 
    \langle x,y\rangle = 
    \begin{cases}
    \max\{R \ge 0 : x_R = y_R\}&r(x) = r(y),\\
    0&r(x)\neq r(y)
    \end{cases}\quad < \infty 
    \end{equation}
(using $x \neq y$ to guarantee finiteness).
Hence, by Proposition \ref{prop:Neumann-formula}, for $x \neq y$ and $R,S \gg 0$,
    \begin{equation} 
    N(x_R,y_S) = g_\mu(r(x_R),r(y_S)) + \langle x_R,y_S\rangle
    \end{equation}
stabilizes, and
\begin{equation}\label{eq:Ninfty}
N_\infty(x,y)=\lim_{R,S\to\infty}N(x_{R},y_{S}) = g_\mu(r(x),r(y)) + \langle x,y\rangle\qquad (x\neq y)
\end{equation}
is finite. It diverges to $+\infty$ on the diagonal, which is excluded by the disjoint-support hypothesis.

Now let $D_{1},D_{2}\in\Z[X(K)]^0$ have disjoint support.
Write 
\begin{equation}
    D_{1}=\sum_{P}n_{P}P, \quad D_{2}=\sum_{Q}m_{Q}Q
\end{equation}
with
$P,Q\in X(K)$, $n_{P},m_{Q}\in\Z$, $\sum n_{P}=\sum m_{Q}=0$ and
$P\neq Q$ whenever $n_{P}m_{Q}\neq0$.
By Definition \ref{defn:two-point},
\begin{equation}\label{eq:N0}
N_{0}(D_{1},D_{2})=\beta\sum_{P,Q}n_{P}m_{Q}N_{\infty}(P,Q).
\end{equation}
Inserting \eqref{eq:Ninfty},
\begin{equation}\label{eq:N0-decomp}
N_{0}(D_{1},D_{2})
 =\beta\sum_{P,Q}n_{P}m_{Q}g_{\mu}(r(P),r(Q))
  +\beta\sum_{P,Q}n_{P}m_{Q}\langle P,Q\rangle.
\end{equation}
Thus the Neumann function decomposition induces a decomposition of the
degree-zero string two-point function into a graph part and a tree part.

The graph part is $-j_{v}$.  Indeed, $r$ extends linearly to
$r:\Z[X(K)]\to\Div(\Gamma)$ and $r(D_{i})\in\Div^{0}(\Gamma)_{\R}$ because
$\deg D_{i}=0$.  Extending $g_{\mu}$ bilinearly,
\begin{equation}
    \sum_{P,Q}n_{P}m_{Q}g_{\mu}(r(P),r(Q))=g_{\mu}(r(D_{1}),r(D_{2})).
\end{equation}
Proposition \ref{prop:graph} gives
\begin{equation}\label{eq:j}
j_{v}(D_{1},D_{2})=\beta(\Phi(D_{1})\cdot\overline{D_{2}})
                 =-\beta\,g_{\mu}(r(D_{1}),r(D_{2})),
\end{equation}
where $\Phi(D_{1})\in\Div^{0}_{\mu}(\Gamma)_{\R}$ is the vertical
correction of Lemma \ref{lem:Phi}.  By Remark \ref{rem:changing-mu} the
bilinear form $g_{\mu}$ on $\Div^{0}(\Gamma)_{\R}$ is independent of
$\mu$, as is $j_{v}$.

The tree part is $i_{v}$.  We claim
\begin{equation}\label{eq:int=depth}
(\overline{P}\cdot\overline{Q})=\langle P,Q\rangle\qquad (P\neq Q).
\end{equation}
If $r(P) \neq r(Q)$, both sides are zero. Indeed, $\langle P,Q\rangle =0$ by definition. The closures $\ol{P}$ and $\ol{Q}$ would intersect on $\cX_\F$, but $\ol{P}$ and $\ol{Q}$ meet $\cX_\F^{\sm}$ in distinct components, hence distinct points of $\cX_\F$. In particular, $\ol{P}$ does not meet $\ol{Q}$, and so $\ol{P}\cdot\ol{Q} = 0$.

Assume $r(P)=r(Q)=c$. If $\ol{P}$ and $\ol{Q}$ do not meet, then $P_1 \neq Q_1$, so
    \begin{equation} 
    \langle P,Q\rangle = 0 = (\ol{P}\cdot\ol{Q}). 
    \end{equation}
We may then assume that $\ol{P}$ and $\ol{Q}$ meet in a common point $x \in \cX^{\sm}(\F)$. 

Since $\cX^{\sm}\to\spec\cO$ is smooth of relative dimension $1$, \'etale-locally at $x$ there is an \'etale morphism $\varphi:U\to\mathbf A^{1}_{\cO}=\spec\cO[t]$ with $U\subset\cX^{\sm}$ open containing $x$, and we may choose $t$ vanishing at $x$. After shrinking $U$, the sections $\ol{P},\ol{Q}$ factor through $U$ and correspond to $\cO$-points $t=a_{P},t=a_{Q}$ with $a_{P},a_{Q}\in\frakm$, because both $P$ and $Q$ reduce to $x$. Intersection numbers are preserved by \'etale base change. Then it suffices to compute the 
scheme-theoretic intersection 
$\cO[t]/(t-a_{P},t-a_{Q})\cong\cO/(a_{P}-a_{Q})$, 
whose length is
    \begin{equation} 
    (\ol P\cdot \ol Q) = v_{K}(a_{P}-a_{Q}). 
    \end{equation}  
Moreover,
\begin{align}
    v_K(a_P - a_Q) \ge R &\iff a_P \equiv a_Q \pmod{\frakm^R}\\
    &\iff P_R = Q_R \\
    &\iff R \le \langle P,Q\rangle.
\end{align}
Hence
\begin{equation}
    v_{K}(a_{P}-a_{Q}) = \max\{R \ge 0 : P_R = Q_R\} =\langle P,Q\rangle.
\end{equation}
This is $(\overline P\cdot\overline Q)$; see \S\ref{sec:preliminaries}.
Thus \eqref{eq:int=depth} holds.

By bilinearity (using that $D_1$ and $D_2$ have disjoint support, and hence $\ol{D_1}$ and $\ol{D_2}$ have no common component),
\begin{equation}
(\overline{D_{1}}\cdot\overline{D_{2}})
   =\sum_{P,Q}n_{P}m_{Q}(\overline P\cdot\overline Q)
   =\sum_{P,Q}n_{P}m_{Q}\langle P,Q\rangle,
\end{equation}
and by \eqref{local height}
\begin{equation}\label{eq:i}
i_{v}(D_{1},D_{2})=-\beta(\overline{D_{1}}\cdot\overline{D_{2}})
                 =-\beta\sum_{P,Q}n_{P}m_{Q}\langle P,Q\rangle.
\end{equation}

Combining \eqref{local height}, \eqref{eq:N0-decomp}, \eqref{eq:j} and \eqref{eq:i},
\begin{align}
N_{0}(D_{1},D_{2})
 &=\beta\,g_{\mu}(r(D_{1}),r(D_{2}))
  +\beta\sum_{P,Q}n_{P}m_{Q}\langle P,Q\rangle 
 \\&=-j_{v}(D_{1},D_{2})-i_{v}(D_{1},D_{2})
 \\&=-h(D_{1},D_{2}). 
\end{align}
Hence for every $D,E \in \Z[X(K)]^0$ with disjoint support on $X$,
\begin{equation}
h(D,E)=-N_{0}(D,E).
\end{equation}
\end{proof}
\end{aiblock}

\begin{humanblock}
\begin{rem}\label{rem:field-extension}
We have chosen the factor $\beta$ such that the height function $h(D,E)$ is invariant under extending scalars from $K$ to a finite extension $K'$ of $K$, and field automorphisms thereof. In other words, if $\sigma : K \to K'$ is a morphism of fields, we have an induced map $\sigma^* : X_{K'} \to X$. We denote by $\sigma : \Z[X(K)] \to \Z[X(K')] = \Z[X_{K'}(K')]$ the induced map. Then for $D,E \in \Z[X(K)]^0$ with disjoint support,
    \begin{equation} 
    h(\sigma(D),\sigma(E)) = h(D,E). 
    \end{equation}
A priori, the left-hand side is interpreted as the height function on $X_{K'}$ defined as above.

A consequence of Theorem \ref{M} is that, with our normalizations, the degree zero string two-point function is also invariant under extending scalars along a morphism of field $K \to K'$. However, the effect of this base change on $G$, for example, is not clear. See Remark \ref{rem:minimal-semistable-model}.
\end{rem}

\begin{rem}
Note that due to momentum conservation, the choice of the measure $\mu$ on $\Gamma$ has no effect in computing string amplitudes.
\end{rem}

\end{humanblock}

\section{The case of good reduction}\label{sec:good}

\begin{humanblock}
In this section, we consider the case where $X$ has good reduction, i.e. $\cX$ is smooth over $\cO$. Under this assumption, many of the calculations in the preceding sections are dramatically simplified.

\begin{rem}\label{rem:good-places}
If one starts with a curve $\mathfrak{X}$ over a number field $\K$, then outside of finitely many places $\nu$ of $\K$, the curve $\mathfrak{X}_\nu = \mathfrak{X}\times_{\spec \cO_{\K,\nu}} \K_\nu$ has good reduction (extending to a smooth model over $\cO_{\K,\nu}$). In the following, one may assume $X = \mathfrak{X}_\nu$ and $K = \K_\nu$ for $\nu$ a place of good reduction for $\mathfrak{X}$.
\end{rem}
\end{humanblock}

\begin{aiblock}

Since $\cX \to \spec \cO$ is smooth, $\cX^{\sm}=\cX$ and the special
fiber $\cX_{\F}$ is smooth, reduced, and irreducible. We write
$\cX_{\F}=C_{0}$ for its unique component. The picture of
\S\ref{sec:preliminaries}--\S\ref{main} collapses as follows, in the order in
which the objects are introduced.

\textbf{Dual graph and measure.} The indexing set $I=\{0\}$ is a singleton, and the dual graph $\Gamma$ of the special fiber $\cX_\F$ has
\begin{equation}
V(\Gamma)=\{C_{0}\}\qquad\text{and}\qquad E(\Gamma)=\varnothing.
\end{equation}
In particular, $\Gamma$ is connected,
$b_{1}(\Gamma)=0$ and the associated metric graph is a point. Any measure
$\mu$ on $V(\Gamma)$ of total volume $1$ is forced to be
\begin{equation}
\mu(C_0)=1,
\end{equation}
hence is the uniform measure $\mu_{u}$.

\textbf{Divisors on the graph.} We see that 
\begin{equation}
    \Div(\Gamma)=\Z\cdot C_{0}\cong\Z,\qquad \Div(\Gamma)_{\R}\cong\R, \qquad \quad\text{and }\Div(\Gamma)_{\R}^{\vee}\cong\R.
\end{equation}
Hence,
\begin{equation}
\Div^{0}(\Gamma)=0,\qquad \Div^{0}_{\mu}(\Gamma)=0,\qquad
\Div^{0}_{\mu}(\Gamma)_{\R}=0,\quad\text{and } \Div^{0}(\Gamma)_{\R}=0.
\end{equation}
The subspace
$\Div(\Gamma)_{\R}\subset\Div(\cX)_{\R}$ is the line spanned by
$\cX_{\F}$.

The reduction map of \S\ref{sec:preliminaries}, which we denoted by $r:X(K)\to V(\Gamma)$, is constant:
\begin{equation}
r(P)=C_0\qquad\text{for all $P\in X(K)$.}
\end{equation}
Hence for $D=\sum n_{P}P\in\Z[X(K)]$, we have 
$\overline{D}\cdot\cX_{\F}=\deg D$ and
\begin{equation}
r(D)=\bigl(\sum_{P}n_{P}\bigr)C_0 = \deg(D)C_0\in\Div(\Gamma).
\end{equation}
In particular, if $\deg D=0$, then $r(D)=0\in \Div^0(\Gamma)$, and so the map $r:\Z[X(K)]^0\to\Div^{0}(\Gamma)_{\R}$
is the zero map.

\textbf{Intersection theory.}
Since there is a unique component $C_0 = \cX_\F$ of the special fiber, the intersection theory on components is trivial. By flatness
$(\cX_{\F}\cdot C_{0})=0$, so with the notation of Lemma~\ref{lem:intersection},
\begin{equation}
M=\bigl((C_{0}\cdot C_{0})\bigr)=[0],\qquad L=-M=[0]\in \operatorname{Mat}_{1\times1}(\Z).
\end{equation}
Thus $\ker M=\Div(\Gamma)_{\R}$ is one-dimensional, spanned by $\cX_{\F}$,
and $\Ima M=0$. Lemma~\ref{lem:intersection} holds trivially: $\Gamma$ is
connected and $M = L$ is the Laplacian of the one-vertex graph.

\textbf{Vertical correction.}
Let $D\in\Z[X(K)]^0$. Since $\Div^0_\mu(\Gamma)=0$, Lemma \ref{lem:Phi} implies that 
    \begin{equation}
        \Phi(D) = 0.
    \end{equation}

\textbf{Local height.}
Definition~\ref{defn:local} becomes, for $D_{1},D_{2}\in\Z[X(K)]^0$ with
disjoint support and $\overline{D_{1}},\overline{D_{2}}$ having no common
component,
\begin{equation}\label{eq:h-good}
h(D_{1},D_{2})=-\beta\bigl((\overline{D_{1}}-\Phi(D_{1}))\cdot\overline{D_{2}}\bigr)
            =-\beta(\overline{D_{1}}\cdot\overline{D_{2}}).
\end{equation}
In particular, the decomposition \eqref{local height} collapses to
\begin{equation}
i_{v}(D_{1},D_{2})=-\beta(\overline{D_{1}}\cdot\overline{D_{2}})=h(D_{1},D_{2}),\qquad
j_{v}(D_{1},D_{2})=\beta(\Phi(D_{1})\cdot\overline{D_{2}})=0.
\end{equation}
Proposition~\ref{prop:properties} is unchanged; (4) says $h$ is independent
of the model, which here is the unique smooth model when it exists.

\textbf{Green's function on the core.} The Green's function of Definition~\ref{defn:greens-function} on the one-point
graph is forced by
$L_{y}g_{\mu}(x,y)=\delta_{x}(y)-\mu(y)=0$ and
$\sum_{y}g_{\mu}(x,y)\mu(y)=0$ to be
\begin{equation}
g_{\mu}\equiv0\quad\text{on }V(\Gamma)\times V(\Gamma).
\end{equation}
Its bilinear extension to $\Div(\Gamma)_{\R}$ is zero, and in particular zero
on $\Div^{0}(\Gamma)_{\R}$. Lemma~\ref{lem:greens-unique} and Proposition~\ref{prop:graph} are trivial.

\textbf{Minimal model.}
In Remark~\ref{rem:minimal-semistable-model}, the minimal regular model
$\cX^{\min}$ coincides with the smooth model $\cX$ itself. There are no
$(-1)$- or $(-2)$-curves in the special fiber, so when $g \ge 2$, the stable model of $\cX$ is $\cX$. Uniqueness of the model $\cX$ up to unique
$\cO$-isomorphism is immediate.

\textbf{Bulk graph.}
Keep the notation of \S\ref{main}. Since $\cX^{\sm}=\cX$, we have $\Gamma_{0}=\{C_0\}$ and
\begin{equation}
V(\Gamma_{1})= \{C_0\}\sqcup \cX(\F),\qquad
V(\Gamma_{R+1})=V(\Gamma_{R})\sqcup \cX(\cO/\frakm^{R+1})
\end{equation}
for $R\ge1$, with an edge joining $x\in\cX(\cO/\frakm^{R+1})$ to its
image in $\cX(\cO/\frakm^{R})$. Hence
$G=\bigcup_{R\ge0}\Gamma_{R}$ is a locally finite rooted tree with root
$v_{0} = C_0$. Its root has $|\cX_{\F}(\F)|$ neighbors (the $\F$-points of the
special fiber), and for $v$ with $d(v)\ge1$,
$|\operatorname{ch}(v)|=q=|\F|$ because
$\cX(\cO/\frakm^{R+1})\to\cX(\cO/\frakm^{R})$ is an
$\mathbf A^{1}_{\F}$-torsor; such a vertex $v$ has one parent $r_{1}(v)$ and $q$ children,
so $\deg(v)=q+1$ when $d(v)\ge1$. 
For $c=v_{0}$, the tree $T_{c}$ of Definition~\ref{defn:G-trees} is all of $V(G)$, while for $v\neq v_{0}$, $T_{v}$ is the subtree rooted at $v$ in the usual sense.

The retraction $r:V(G)\to V(\Gamma)$ of Definition~\ref{defn:G-trees} is constant: $r\equiv v_{0}$. Hence in Definition~\ref{defn:common-ancenstor-depth}
the case $r(v)\neq r(w)$ never occurs. For $v,w\in V(G)$,
\begin{equation}
\langle v,w\rangle =\min\{d(v),d(w),\max\{R\ge0:v_{R}=w_{R}\}\},
\end{equation}
and for $x\neq y$ in $\partial G=X(K)$,
\begin{equation}\label{eq:depth-good}
\langle x,y\rangle =\max\{R\ge0:x_{R}=y_{R}\}\in\N,
\end{equation}
with $\langle x,x\rangle=\infty$.
In particular, $\langle x,y\rangle=0$ if and only if $x_{1}\neq y_{1}$ in $\cX(\F)$, i.e. the reductions in the special fiber are distinct. This is exactly the situation of
\eqref{eq:int=depth} in the general proof.

\textbf{Normal derivative and action.}
Lemma~\ref{lem:normal-derivative-implications} says:
if $Lh=0$ outside the root and $\partial_{n}h=0$ on $\partial G$, then $h$ is
constant on each $T_{v}$ for $v\neq v_{0}$. Hence $h$ is determined by its value at $v_{0}$.

\textbf{Neumann function.}
We extend $\mu$ by zero to $G$, so $\mu$ is $\delta_{v_{0}}$. The Poisson equation in Definition~\ref{defn:bulk-neumann} becomes: 
\begin{equation}\label{eq:Poisson-good}
L_{u}N(u,v)=\delta_{v}(u)-\delta_{v_{0}}(u).
\end{equation}

Proposition~\ref{prop:Neumann-formula} simplifies dramatically because
$g_{\mu}\equiv0$. Up to the additive constant fixed by
$\sum_{x}\mu(x)N(x,y)=0$, i.e. $N(v_{0},y)=0$,
\begin{equation}\label{eq:N-good}
N(v,w)=\langle v,w\rangle\qquad\text{for all $(v,w) \in V(G)\times V(G)$.}
\end{equation}
In the proof of Proposition~\ref{prop:Neumann-formula}, we have $N_{0}(v,w)=g_{\mu}(r(v),r(w))+\langle v,w\rangle=
\langle v,w\rangle$.
The verification of (1)-(3) is the
computation of $L\langle\cdot,w\rangle$ in the proof of Proposition~\ref{prop:Neumann-formula}.

Passing to the asymptotic boundary as in \S\ref{main}, for $x\neq y$ in
$X(K)$,
\begin{equation}\label{eq:Ninfty-good}
N_{\infty}(x,y)=\lim_{R,S\to\infty}N(x_{R},y_{S})=\langle x,y\rangle,
\end{equation}
and $N_{\infty}(x,x)=+\infty$. This is \eqref{eq:Ninfty} with
$g_{\mu}=0$.

\textbf{Two-point function and main theorem with good reduction.}
For $D,E \in \Z[X(K)]^0$ with disjoint support, write 
\begin{equation}
    D=\sum n_{P}P\qquad\text{and}\qquad E=\sum m_{Q}Q.
\end{equation}
Then Definition~\ref{defn:two-point} becomes
\begin{equation}\label{eq:N0-good}
N_{0}(D,E)=\beta\sum_{x,y}v_{x}(D)v_{y}(E)N_{\infty}(x,y)
          =\beta\sum_{P,Q}n_{P}m_{Q}\langle P,Q\rangle,
\end{equation}
and Theorem~\ref{M} in this case is still the equality
\begin{equation}
h(D,E)=-N_{0}(D,E),
\end{equation}
i.e. by \eqref{eq:h-good} and \eqref{eq:N0-good},
\begin{equation}
(\overline{D_{1}}\cdot\overline{D_{2}})=\sum_{P,Q}n_{P}m_{Q}\langle P,Q\rangle.
\end{equation}
By bilinearity, this reduces to the pointwise identity
\eqref{eq:int=depth},
\begin{equation}
(\overline{P}\cdot\overline{Q})=\langle P,Q\rangle\quad\text{(for $P\neq Q$)},
\end{equation}
proved generally during the proof of Theorem~\ref{M}. In the case of good reduction, the \'etale-local computation there is the critical part of the proof, and the string two-point function directly computes the intersection number on the smooth model.

Thus, when $X$ has good reduction, Theorem~\ref{M} reduces to the identification of intersection multiplicity with the common ancestor depth on the bulk graph.

\end{aiblock}

\section{Discussion}\label{sec:discussion}
\begin{humanblock}
We have shown that the local N\'eron pairing on an arbitrary algebraic curve (at places of semistable reduction) can be computed as the boundary limit of the Neumann function of the corresponding $p$-adic worldsheet action. \MuseSpark has been useful at every stage of this project. From the very outset, \MuseSpark confirmed the key insight that the form of  \cite[Eq. 3.2.1]{CMZ1989} for the Neumann function of the $p$-adic string worldsheet action defined on the bulk graph of a genus 1 curve could be generalized by replacing the loop term with a general Green's function on the core graph, and that the boundary limit of this generalized Neumann function reproduces the N\'eron pairing when evaluated on divisors of degree zero, providing a broad generalization of the identification initiated in \cite{HJ2026}. As evidence of the original conjecture began to accumulate, \MuseSpark served as a powerful tool for checking the logical soundness of our arguments and iteratively refining them, in some cases producing large blocks of useful material that needed only light editing, or no editing at all before being included in the manuscript. In a future paper, we anticipate removing the semistable assumption in the main theorem \ref{M} and generalizing this result to pairings between divisors of arbitrary degree with disjoint support (e.g. a pair of distinct points).  

The program developed in this paper suggests a number of possible directions for further investigation which we plan to explore in future articles. The work we have presented here, along with the majority of the literature on $p$-adic string theory, has focused exclusively on real bulk scalar fields. On the other hand, Archimedean string theory generically accommodates fields of many different types arising as various resonances of open and closed strings. Consequently, one might reasonably hope to enrich the story of the interplay between arithmetic geometry and $p$-adic string theory by considering the potential for bulk actions associated with complex scalar fields and spinning fields---such as those considered in \cite{Gubser_2019}---to compute further invariants of arithmetic curves and their associated Jacobian varieties. Preliminary investigations suggest that the Neumann function for complex scalar fields coupled to a background electromagnetic field on the bulk graph of a Mumford curve may be related to height functions on covering spaces of the boundary curve associated with torsion characters of the $U(1)$ gauge group---i.e. Wilson loops computed on the reduction graph.

Another possible avenue for future investigation would be to extend the approach taken in \cite{huang2021greensfunctionsvladimirovderivatives}, where  
Green's functions for the so-called Vladimirov derivative were computed in the setting of $p$-adic string theory. In that approach, one associates  a field theory on each local completion of a given number field $K$. When $K=\mathbb{Q}$, the relevant field theory is the dual CFT of the $p$-adic string worldsheet defined over the Bruhat-Tits tree, as in \cite{Z1989}. The generalization provided here suggests a clear path forward for generalizing this approach by systematically studying the boundary theories defined on any algebraic curve. One would expect that the boundary limit of the Neumann functions here identified with the local N\'eron pairing should be closely related to the Green's functions for the boundary theories obtained by iteratively integrating out the bulk fields. 

While the study of these nonlocal boundary theories may be of substantial interest in and of themselves, they also presumably provide a starting-point for closing the triangle of relations amongst three manifestly inter-related areas of research---arithmetic geometry, $p$-adic string theory, and AdS/CFT holography. Here we have focused on connecting $p$-adic string theory with arithmetic geometry, while much of the recent literature on $p$-adic string theory has focused on connections to AdS/CFT holography. The boundary action approach to computing Green's functions directly on the boundary curve would close the third leg of this triangle, directly connecting arithmetic geometry of arbitrary algebraic curves with two dimensional conformal field theory.  In fact, Yuri Manin anticipated such a triangle of relations over twenty years ago in \cite{Manin:2002hn}. 

Among many other insights, that paper noted that there was a close analogy between the classical solutions of three-dimensional gravity in the presence of a cosmological constant, which, due to the topological nature of three-dimensional Einstein gravity, can be characterized as quotients of global $\textrm{AdS}_{3}$ by a Schottky group, and the construction of Mumford curves as the quotient of a domain of discontinuity by a Schottky group. The genus one case of this analogy suggests a relation between the Tate curve and the BTZ black hole, which was already observed in \cite{Manin:2002hn} and has been further developed in \cite{ebert2023probing, Chen_2021, Chen:2021rsy} in the context of tensor network theory and holographic black hole entropy. The results of this paper supply the groundwork for pushing this analogy further, and suggest new holographic descriptions of handlebody black holes and conical defects in $\textrm{AdS}_3$ that could naturally correspond to $p$-adic string theories, and their corresponding boundary CFTs on the bulk graphs associated with Mumford curves and algebraic curves with good reduction.
\end{humanblock} 

\section*{Acknowledgments}
The authors would like to thank Ricky Simanjuntak for discussions at various stages of the project and for his feedback on the final draft.


\bibliographystyle{alpha}
\bibliography{bib.bib}

\end{document}

%% file: stylelibrary.tex
\usepackage[many]{tcolorbox} 
\usepackage[normalem]{ulem} 

\newlength{\framelinewidth}
\newlength{\marginsep}
\newlength{\defparindent}
\newlength{\boxparskip}
\definecolor{aicolor}{HTML}{038DFC} 
\definecolor{editedaicolor}{HTML}{2B65C6}
\definecolor{humancolor}{HTML}{22AA22}  
\definecolor{aiassistedcolor}{HTML}{003300}
\definecolor{defaultcolback}{HTML}{FFFFFF}  
\newcommand{\opacityFrame}{0.5} 
\newcommand{\opacityText}{0.7} 

\newif\iffootaux
\newcounter{footaux}
\newcounter{auxpage}
\makeatletter

\def\tcb@footnote@setup{
\let\footnotetext=\footaux
\let\footnote=\footnoteaux
}
  
\def\footnoteaux{\@ifnextchar[\@xfootnoteaux{\stepcounter{footnote}%
  \footnotemark[\thefootnote]\@footaux[\thefootnote]}}
  
\def\@xfootnoteaux[#1]{\footnotemark[#1]\@footaux[#1]}

\def\footaux{\@ifnextchar[\@footaux{\@footaux[\thefootnote]}}
\def\@footaux[#1]#2{\protected@write{\@auxout}{\let\theauxpage\relax}{\string\newfootnote{\theauxpage}{#1}{#2}}}

\newcommand{\newfootnote}[3]{
  \ifnum#1=1\relax
    \footnotetext[#2]{#3}%
  \else
    \stepcounter{footaux}%
    \expandafter\xdef\csname footauxpage\thefootaux\endcsname{#1}%
    \expandafter\xdef\csname footauxnumber\thefootaux\endcsname{#2}%
    \expandafter\protected@xdef\csname footauxtext\thefootaux\endcsname{#3}%
  \fi}

\newcommand{\addfootaux}{\loop
  \@ifundefined{footauxpage\thefootaux}{\footauxfalse}{%
    \count1=\csname footauxpage\thefootaux\endcsname\relax
    \advance\count1 by -1
    \ifnum\count1=\value{auxpage}%
      \expandafter\let\expandafter\footauxnumber\csname footauxnumber\thefootaux\endcsname
      \expandafter\let\expandafter\footauxtext\csname footauxtext\thefootaux\endcsname
      \footnotetext[\footauxnumber]{\footauxtext}%
      \footauxtrue
    \else
      \footauxfalse
    \fi}
  \iffootaux
    \global\expandafter\let\csname footauxpage\thefootaux\endcsname\relax
    \global\expandafter\let\csname footauxnumber\thefootaux\endcsname\relax
    \global\expandafter\let\csname footauxtext\thefootaux\endcsname\relax
    \stepcounter{footaux}%
  \repeat
\stepcounter{auxpage}}
\makeatother

\AtBeginDocument{\setcounter{footaux}{1}}
\AddToHook{shipout/after}{\addfootaux}

\makeatletter
\tcbset{
    roundbox/.style={
    rounded corners,
    arc=3mm,
    boxrule=\framelinewidth
  },
  rectanglebox/.style={
    sharp corners,  
    boxrule=\framelinewidth
  },
    linemargin/.style={
    sharp corners,   
    leftrule=\framelinewidth,    
    rightrule=-0.1mm,            
    toprule=-0.1mm,              
    bottomrule=-0.125mm,         
    colback=white,  
    oversize,
    left=\marginsep,                                
    right=\marginsep,
    top=0.5pt,
    bottom=0.5pt,
    before skip=0.5\baselineskip,
    after skip=0.5\baselineskip
  },
  alignoptions/.style={
    left=\marginsep,                                   
    right=\marginsep,
    top=0.5pt,
    bottom=0.5pt,
    before skip=0.5\baselineskip,
    after skip=\parskip,
    before upper={
    \parindent=\defparindent
    \setlength{\parskip}{\boxparskip}
    }
  },
  footnoteformat/.style={
  before upper app=\tcb@footnote@setup
  }
}
\makeatother

\tcbset{
  enhancebreak/.style={
    enhanced,
    breakable,    
    skin first=enhanced,
    skin middle=enhanced,
    skin last=enhanced,
    oversize,
  },
}

\newtcolorbox{labeledblock}[3][]{
    colframe=#2,opacityframe=\opacityFrame,
    enhancebreak, alignoptions, linemargin, 
    colback=white,
    overlay={
    \node[
    #2, font=\tiny\bfseries\sffamily, 
    rotate=90, anchor=east, align=right,
    text opacity=\opacityText
      ]
      at ([xshift=-\marginsep-\framelinewidth/2, yshift=3pt]frame.north west) {#3};
    }, footnoteformat,
    #1
}

\newtcolorbox{humanblock}[1][]{
    colframe=humancolor, opacityframe=\opacityFrame,
    enhancebreak, alignoptions, linemargin,
    colback=white,
    overlay={
    \node[
    humancolor, font=\tiny\bfseries\sffamily, 
    rotate=90, anchor=east, align=right, 
    text opacity=\opacityText
      ]
      at ([xshift=-\marginsep-\framelinewidth/2, yshift=3pt]frame.north west) {Human};
    }, footnoteformat,
    #1
}

\newtcolorbox{aiassistedblock}[1][]{
    colframe=aiassistedcolor, opacityframe=\opacityFrame,
    enhancebreak, alignoptions, linemargin,
    colback=white,
    overlay={
    \node[aiassistedcolor, font=\tiny\bfseries\sffamily, rotate=90, anchor=east, align=right,
      text opacity=\opacityText
      ]
      at ([
      xshift=-\marginsep-\framelinewidth/2-4pt, yshift=3pt
      ]frame.north west) {Human: \\ AI-assisted};
    }, footnoteformat,
    #1
}

\newtcolorbox{aiblock}[1][]{
    colframe=aicolor, opacityframe=\opacityFrame,
    enhancebreak, alignoptions, linemargin, 
    colback=white,
    overlay={
    \node[aicolor, font=\tiny\bfseries\sffamily, rotate=90, anchor=east, align=right,
      text opacity=\opacityText
      ]
      at ([xshift=-\marginsep-\framelinewidth/2, yshift=3pt]frame.north west) {AI};
    }, footnoteformat,
    #1
}

\newtcolorbox{editedaiblock}[1][]{
    colframe=editedaicolor, opacityframe=\opacityFrame,
    enhancebreak, alignoptions, linemargin, 
    colback=white,
    overlay={
    \node[editedaicolor, font=\tiny\bfseries\sffamily, rotate=90, anchor=east, align=right,
      text opacity=\opacityText
      ]
      at ([
      xshift=-\marginsep-\framelinewidth/2, yshift=3pt]frame.north west) {Edited AI};
    }, footnoteformat,
    #1
}

\gdef\dashpattern{\kern.05em\lower.3ex\vbox{\hrule width.2em\kern.1ex}}

\def\humanul{\textcolor{humancolor}\bgroup\markoverwith{\kern.05em\lower.3ex\vbox{\hrule width.2em\kern.1ex}\kern.05em}\ULon}

\def\aiul{\textcolor{aicolor}\bgroup\markoverwith{\kern.05em\lower.3ex\vbox{\hrule width.2em\kern.1ex}\kern.05em}\ULon}